\documentclass[aps,prl,longbibliography,showpacs,twocolumn,superscriptaddress]{revtex4-2}
\usepackage{amsmath,amssymb,amsfonts,bm}
\usepackage{booktabs}
\usepackage{braket}
\usepackage{graphicx}
\usepackage{epstopdf}
\usepackage{dcolumn}
\usepackage{mathrsfs}
\usepackage{bbold}
\usepackage{dsfont}
\usepackage{float}
\usepackage{soul}
\usepackage[colorlinks=true,linkcolor=blue,citecolor=blue, urlcolor=blue,bookmarks=false]{hyperref}
\usepackage{amsbsy}
\usepackage{stmaryrd}
\usepackage{babel}
\usepackage{tgtermes}
\usepackage{multirow}
\usepackage[title,titletoc]{appendix}

\begin{document}

\title{True Chiral Phonons in Two Dimensions: Helicity Textures and Thermal Responses}

\author{Chenxin Sun}
\affiliation{Institute for Structure and Function $\&$ Department of Physics $\&$ Chongqing Key Laboratory for Strongly Coupled Physics, Chongqing University, Chongqing 400044, People's Republic of China}
\affiliation{Center of Quantum Materials and Devices, Chongqing University, Chongqing 400044, People's Republic of China}

\author{Shengpu Huang}
%\thanks{These authors contributed equally to this work.}
\affiliation{Institute for Structure and Function $\&$ Department of Physics $\&$ Chongqing Key Laboratory for Strongly Coupled Physics, Chongqing University, Chongqing 400044, People's Republic of China}
\affiliation{Center of Quantum Materials and Devices, Chongqing University, Chongqing 400044, People's Republic of China}

\author{Jing Fan}
\affiliation{Center for Computational Science and Engineering, Southern University of Science and Technology, Shenzhen 518055, China}

\author{Dong-Hui Xu}
\affiliation{Institute for Structure and Function $\&$ Department of Physics $\&$ Chongqing Key Laboratory for Strongly Coupled Physics, Chongqing University, Chongqing 400044, People's Republic of China}
\affiliation{Center of Quantum Materials and Devices, Chongqing University, Chongqing 400044, People's Republic of China}

\author{Rui Wang}
\email[]{rcwang@cqu.edu.cn}
\affiliation{Institute for Structure and Function $\&$ Department of Physics $\&$ Chongqing Key Laboratory for Strongly Coupled Physics, Chongqing University, Chongqing 400044, People's Republic of China}
\affiliation{Center of Quantum Materials and Devices, Chongqing University, Chongqing 400044, People's Republic of China}

\author{Da-Shuai Ma}
\email{mads@cqu.edu.cn}
\affiliation{Institute for Structure and Function $\&$ Department of Physics $\&$ Chongqing Key Laboratory for Strongly Coupled Physics, Chongqing University, Chongqing 400044, People's Republic of China}
\affiliation{Center of Quantum Materials and Devices, Chongqing University, Chongqing 400044, People's Republic of China}


\begin{abstract}
Circular polarization does not establish true phonon chirality in two-dimensional (2D) crystals, where conventional planar rotations yield zero helicity. Here, we classify phonon helicity across all 80 layer groups under time-reversal symmetry and derive selection rules for the phonon thermal Edelstein tensor. Our results show that finite helicity requires in-plane angular momentum generated by phase-shifted in-plane and out-of-plane atomic displacements. Inversion and horizontal mirror or glide symmetries forbid helicity in 46 groups,  whereas the remaining 34 support nodeless s-wave textures in 17 chiral layers and even-parity $d$-, $g$-, and $i$-wave textures in 17 nonchiral
layers.  While in-plane thermal responses reflect these helicity symmetries, low-symmetry helicity-forbidden layers can still sustain sizable out-of-plane angular momentum, revealing a decoupling between microscopic helicity and macroscopic transport. First-principles calculations on six real 2D materials validate all predicted textures and thermal responses. Our framework provides rigorous symmetry guidelines for probing true chiral lattice waves and harnessing phonon angular momentum in nonmagnetic 2D quantum devices.
\end{abstract}

\maketitle

\textit{\textcolor{blue}{Introduction.}}---Chiral phonons, collective circular or elliptical lattice vibrations carrying nonzero phonon angular momentum (PAM)\cite{ref1,ref2,ref3,ref4,ref5,ref6,ref7,ref8,ref9,ref10,ref11,ref12,ref13,ref14,ref15,ref16,ref17,ref18,ref19,ref20,ref21,ref22} and effective magnetic moments\cite{ref23,ref24,ref25,ref26,ref27,ref28,ref29,ref30,ref31,ref32,ref33}, overturn the conventional view that phonons transport only energy and linear momentum. By mediating angular-momentum exchange among electrons, spins, photons, and the lattice, they drive valley-selective optical transitions\cite{ref34,ref35,ref36,ref37,ref38,ref39}, dark-exciton brightening\cite{ref40,ref41,ref42,ref43,ref44,ref45}, ultrafast spin-to-lattice angular-momentum transfer\cite{ref46,ref47,ref48,ref49}, giant phonon magnetism\cite{ref50,ref51,ref52,ref53}, light-induced magnetization\cite{ref23,ref54,ref55,ref56}, the phonon thermal Edelstein effect\cite{ref57,ref58,ref59,ref60,ref61}, and chirality-induced spin selectivity\cite{ref59,ref62,ref63,ref64,ref65}. Consequently, chiral phonons offer versatile quantum carriers for dissipationless spintronics, valleytronics, optomagnetic memory, and thermal angular-momentum devices\cite{ref67,ref68,ref69,ref70,ref71}.

\begin{figure}[!b]
\includegraphics[width=\linewidth]{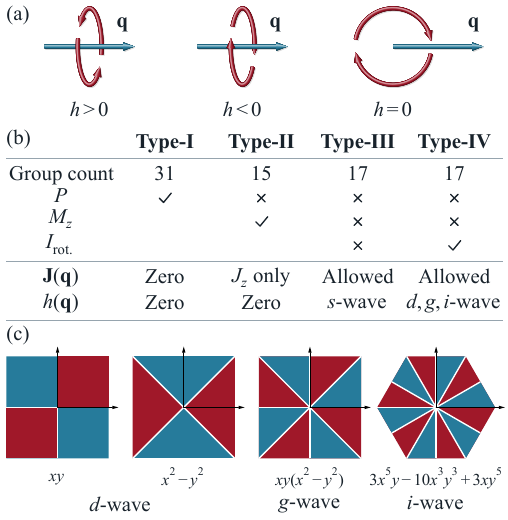}
\caption{\label{fig:fig1}Classification of 2D phonon chirality.
(a) A ``chiral phonon'' is well defined by phonon helicity, $h(\mathbf{q})=\hat{\mathbf{q}}\cdot\mathbf{J}(\mathbf{q})$. A phonon with nonzero helicity must carry nonzero angular momentum, whereas the helicity vanishes when the angular momentum has only a $J_z$ component.
(b) Classification scheme of 2D phonon chirality across all 80 layer groups. Here, $P$, $M_z$, and $I_{\mathrm{rot}}$ denote spatial inversion, out-of-plane mirror reflection, and improper rotational symmetry, respectively.
(c) $d$-, $g$-, and $i$-wave patterns of phonon chirality in the 2D Brillouin zone.
}
\end{figure}

Despite these advances, a conceptual gap persists between two-dimensional (2D) and three-dimensional (3D) chiral phonons. In 3D crystals, true chirality follows Barron's criterion\cite{ref73} and is quantified by nonzero phonon helicity $h(\mathbf{q})=\hat{\mathbf{q}}\cdot\mathbf{J}(\mathbf{q})\neq 0$, where $\mathbf{J}(\mathbf{q})$ is the PAM and $\hat{\mathbf{q}}=\mathbf{q}/|\mathbf{q}|$ is the unit wave vector, signifying a propagating helical lattice wave whose left- or right-handedness is fixed by the sign of $h(\mathbf{q})$, as shown in Fig.~\ref{fig:fig1}(a)\cite{ref16,ref67}. In 2D crystals, by contrast, chirality has conventionally been attributed solely to $\mathbf{J}(\mathbf{q})$, primarily out-of-plane $J_z$ from planar rotations\cite{ref3,ref5,ref77}; because $J_z\perp\mathbf{q}$, such modes yield $h(\mathbf{q})=0$, representing circular polarization rather than true helical waves. This raises a central question: Can truly chiral phonons exist in 2D? Physically, atomic vibrations in 2D crystals remain three-dimensional, allowing out-of-plane trajectory tilting that can generate in-plane angular momentum and finite helicity. Yet, how symmetry governs 2D phonon helicity and its macroscopic thermal angular-momentum responses remains elusive.

\begin{table*}[tb]
\caption{\label{tab:table1}Symmetry classification of phonon helicity in the allowed two-dimensional layer groups. Layer-group numbers and symbols follow the standard settings of the Bilbao Crystallographic Server (BCS)\cite{deLaFlor2021}, and their corresponding Hermann--Mauguin symbols\cite{Kopsky2010} can be found in the Supplemental Material (SM) \cite{SM}. Point-group irreps are given in the Mulliken notation of the BCS Point Group. Point groups are given in Schoenflies notation, with oriented Hermann--Mauguin symbols in parentheses where needed to distinguish crystallographic directions. Here, $x=q_x$ and $y=q_y$ are orthonormal Cartesian momentum components.}
\renewcommand{\arraystretch}{1.2}
\begin{ruledtabular}
\begin{tabular}{
    >{\raggedright\arraybackslash}p{11mm}
    >{\raggedright\arraybackslash}p{34mm}
    >{\raggedright\arraybackslash}p{41mm}
    >{\raggedright\arraybackslash}p{35mm}
    >{\centering\arraybackslash}p{45mm}
}
Wave & Layer groups & Point group
     & Point-group irrep (Mulliken) & Characteristic polynomial \\
\hline
\multirow{2}{*}{$s$-wave}
& 1, 3, 8--10, 19--22, 49, 65, 73
& $C_1$, $C_2$, $D_2$, $C_4$, $C_3$, $C_6$
& $A$ & \multirow{2}{*}{$1$} \\
\cline{2-4}
& 53--54, 67--68, 76
& $D_4$, $D_3$, $D_6$
& $A_1$ & \\
\hline
$d$-wave & 11--13
& $C_s\;(\mathrm{m11})$
& $A''$ & $xy$ \\
$d$-wave & 23--26
& $C_{2v}\;(\mathrm{mm2})$
& $A_2$ & $xy$ \\
$d$-wave & 50
& $S_4$
& $B$ & $\{x^2-y^2,\;xy\}$ \\
$d$-wave & 57--58
& $D_{2d}\;(\bar{4}2\mathrm{m})$
& $B_1$ & $x^2-y^2$ \\
$d$-wave & 59--60
& $D_{2d}\;(\bar{4}\mathrm{m}2)$
& $B_1$ & $xy$ \\
\hline
$g$-wave & 55--56
& $C_{4v}$
& $A_2$ & $xy(x^2-y^2)$ \\
\hline
$i$-wave & 69, 70
& $C_{3v}\;(\mathrm{3m1},\,\mathrm{31m})$
& $A_2$ & $3x^5y-10x^3y^3+3xy^5$ \\
$i$-wave & 77
& $C_{6v}$
& $A_2$ & $3x^5y-10x^3y^3+3xy^5$ \\
\end{tabular}
\end{ruledtabular}
\end{table*}

Here, we resolve both questions by establishing a complete symmetry classification of 2D phonon helicity across all 80 layer groups, as summarized in Fig.~\ref{fig:fig1}(b), and by deriving the corresponding selection rules for the phonon thermal Edelstein tensor. We show that spatial inversion and horizontal mirror (or glide) operations enforce $h(\mathbf{q})=0$ in 46 layer groups, whereas the remaining 34 groups host nodeless $s$-wave textures in 17 chiral layers and symmetry-protected, even-parity $d$-, $g$-, and $i$-wave textures in 17 structurally nonchiral layers, as illustrated in Fig.~\ref{fig:fig1}(c). First-principles calculations on six representative monolayers confirm these distinct momentum-space textures and reveal a striking decoupling in the thermal response: horizontal mirror or glide symmetry suppresses both $h(\mathbf{q})$ and the in-plane response $\boldsymbol{\alpha}_{\parallel}$, yet low-symmetry layers such as SnS still sustain a sizable out-of-plane response $\alpha_{zx}$, as the surviving $J_z$ avoids Brillouin-zone cancellation in the absence of out-of-plane rotational symmetries.

\begin{figure*}[t]
\includegraphics[width=\linewidth]{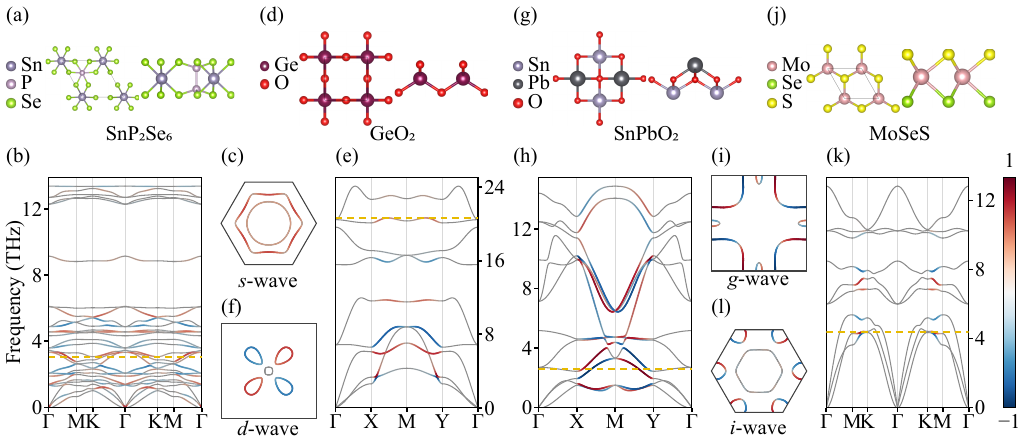}
\caption{\label{figure2}Crystal structures and phonon-helicity textures of four representative two-dimensional materials. (a)--(c) SnP$_2$Se$_6$ (LG 67, $D_3$), (d)--(f) GeO$_2$ (LG 59, $D_{2d}$), (g)--(i) SnPbO$_2$ (LG 55, $C_{4v}$), and (j)--(l) MoSeS (LG 69, $C_{3v}$). (a), (d), (g), and (j) Top and side views of the optimized crystal structures. (b), (e), (h), and (k) Phonon dispersions along high-symmetry paths, with the phonon branches color-coded according to their helicity. The yellow dashed lines indicate the selected frequencies of 3.043, 20.672, 2.564, and 4.362 THz, respectively. (c), (f), (i), and (l) Phonon helicity distributions along the corresponding iso-frequency contours in the two-dimensional Brillouin zone, exhibiting $s$-, $d$-, $g$-, and $i$-wave textures, respectively. Red and blue indicate positive and negative helicities, respectively, with their magnitudes represented by the common color scale.
} 
\end{figure*}

\textit{\textcolor{blue}{Classification of 2D phonon-helicity textures.}}---Consider a 2D crystal in the $xy$ plane ($z$ normal). While the absence of out-of-plane periodicity restricts the wave vector to $\mathbf{q}=(q_x,q_y,0)$, three-dimensional atomic displacements $\mathbf{u}=(u_x,u_y,u_z)$ yield the PAM of phonon branch $\nu$ as $\mathbf{J}_{\nu\mathbf{q}}=-i\hbar\sum_{\kappa}\mathbf{e}_{\nu\mathbf{q},\kappa}^{*}\times\mathbf{e}_{\nu\mathbf{q},\kappa}$~\cite{ref2}, where $\mathbf{e}_{\nu\mathbf{q},\kappa}$ is the normalized polarization vector of atom $\kappa$ in the primitive cell. Suppressing the branch index $\nu$ for brevity, projecting $\mathbf{J}(\mathbf{q})$ onto $\hat{\mathbf{q}}=\mathbf{q}/|\mathbf{q}|$ for $\mathbf{q}\neq\mathbf{0}$ defines the phonon helicity
\begin{equation}
	h(\mathbf{q})=\hat{\mathbf{q}}\cdot\mathbf{J}(\mathbf{q})
	=\frac{q_xJ_{x}(\mathbf{q})+q_yJ_{y}(\mathbf{q})}{|\mathbf{q}|}.
	\label{eq:hh}
\end{equation}
Because $J_z\perp\mathbf{q}$ drops out, finite 2D helicity relies exclusively on $J_{x,y}$, generated microscopically when phase-shifted hybridization between $u_z$ and $(u_x,u_y)$ tilts atomic orbits out of the $xy$ plane.

Under a layer-group operation $\{R|\boldsymbol{\tau}\}$ with $R=\mathrm{diag}(A,\eta)$ ($A\in O(2)$, $\eta=\pm 1$), $\boldsymbol{\tau}$ only permutes equivalent sublattices and introduces site-dependent phases that cancel in $\sum_{\kappa}\mathbf{e}_{\nu\mathbf{q},\kappa}^{*}\times\mathbf{e}_{\nu\mathbf{q},\kappa}$. For nondegenerate modes (and for the summed multiplet at degenerate points), $\mathbf{q}$ transforms as a polar vector while the axial vector $\mathbf{J}$ transforms under $\det(R)R$:
\begin{equation}
	\mathbf{J}(R\mathbf{q})=\det(R)R\mathbf{J}(\mathbf{q}),\qquad
	h(R\mathbf{q})=\det(R)h(\mathbf{q}).
	\label{eq:R}
\end{equation}
Thus, improper operations ($\det(R)=-1$) reverse helicity. Meanwhile, time-reversal symmetry $\mathcal{T}$ reverses both momentum and angular momentum,
\begin{equation}
    \mathbf{J}(-\mathbf{q})=-\mathbf{J}(\mathbf{q}),\qquad
    h(-\mathbf{q})=h(\mathbf{q}),
	\label{eq:T}
\end{equation}
making $h(\mathbf{q})$ $\mathcal{T}$-even. Helicity therefore transforms as the one-dimensional pseudoscalar representation $\chi_h(R)=\det(R)$.

Classifying all 80 layer groups via Eqs.~\eqref{eq:R} and~\eqref{eq:T}, as summarized in Fig.~\ref{fig:fig1}(b) and Table~\ref{tab:table1}, reveals two mechanisms that forbid $h(\mathbf{q})$ across the Brillouin zone. Inversion $\mathcal{P}$ ($R=-I_3$) yields $\mathbf{J}(-\mathbf{q})=\mathbf{J}(\mathbf{q})$, which with Eq.~\eqref{eq:T} enforces $\mathbf{J}(\mathbf{q})=\mathbf{0}$ and $h(\mathbf{q})=0$ in 31 centrosymmetric groups (Type-I). Another 15 noncentrosymmetric groups possess a horizontal mirror $M_z$ or glide $\widetilde{M}_z$ with $R=\mathrm{diag}(1,1,-1)$ (Type-II); leaving $\mathbf{q}$ invariant yet flipping $J_{x,y}$, it enforces $h(\mathbf{q})=0$ while permitting nonzero $J_z$. Thus, 46 groups forbid 2D helicity.

The remaining 34 groups allow nonzero $h(\mathbf{q})$, as listed in Table~\ref{tab:table1}. Seventeen structurally chiral groups contain only proper rotations ($\det(R)=1$, Type-III), leaving $h(\mathbf{q})$ invariant under all point operations and permitting nodeless $s$-wave textures without symmetry-enforced sign reversals, though $h(\mathbf{q})$ need not be constant or isotropic.

The other 17 nonchiral groups (Type-IV) contain improper operations ($\det(R)=-1$) that flip $h(\mathbf{q})$. Because Eq.~\eqref{eq:T} enforces even parity $h(-\mathbf{q})=h(\mathbf{q})$, odd-parity $p$- and $f$-waves are forbidden, and combining $\mathcal{T}$ with vertical mirrors doubles the nodal lines in $C_s$ and $C_{3v}$. Table~\ref{tab:table1} lists the Mulliken label of $\chi_h(R)=\det(R)$ and its lowest-degree even-polynomial basis in $(q_x,q_y)$: $d$-wave (12 groups), $g$-wave (2 groups), and $i$-wave (3 groups), as shown in Fig.~\ref{fig:fig1}(c). Their zeros define the symmetry-protected nodal lines, explaining why $D_{2d}$ pins nodes along diagonals ($\bar{4}2\mathrm{m}$) or Cartesian axes ($\bar{4}\mathrm{m}2$), whereas $S_4$ lacks vertical mirrors, allowing any combination of $q_x^2-q_y^2$ and $q_xq_y$ with $\bar{4}$-enforced $d$-wave sign reversals along unpinned nodal directions.

\textit{\textcolor{blue}{First-principles validation of chiral phonon helicity.}}---To test our symmetry classification, we perform first-principles calculations on six dynamically stable monolayers (see SM~\cite{SM} for computational details, optimized structural parameters, and Cartesian $J_{x,y,z}$-resolved phonon dispersions). Figs.~\ref{figure2}(a)-\ref{figure2}(l) summarize the crystal structures, helicity-resolved phonon dispersions evaluated via Eq.~\eqref{eq:hh}, and representative iso-frequency helicity contours for four helicity-allowed compounds. The SnP$_2$Se$_6$ monolayer (LG 67, $D_3$) shown in Fig.~\ref{figure2}(a) possesses only proper rotations, yielding a nodeless $s$-wave helicity texture across its phonon branches, as illustrated in Fig.~\ref{figure2}(b); accordingly, the representative contours at $3.043\,$THz in Fig.~\ref{figure2}(c) maintain a uniform positive sign. By contrast, the GeO$_2$ monolayer (LG 59, $D_{2d}$) depicted in Fig.~\ref{figure2}(d) hosts improper operations, namely the fourfold rotoinversion $\bar{4}$ and vertical mirror planes $M_x$ and $M_y$, which enforce a $d_{xy}$-wave texture of phonon helicity across its branches, as displayed in Fig.~\ref{figure2}(e). Consequently, the representative iso-frequency contour at $20.672\,$THz in Fig.~\ref{figure2}(f) exhibits four alternating-sign quadrants, with the nodal lines pinned along the mirror-invariant $q_x$ and $q_y$ axes.

To verify the existence of higher-order phonon-helicity textures, we select two widely studied Janus monolayers, SnPbO$_2$ (LG 55, $C_{4v}$) and MoSeS (LG 69, $C_{3v}$). For the SnPbO$_2$ monolayer presented in Fig.~\ref{figure2}(g), the combination of a fourfold rotation $C_4$ and four vertical mirror planes enforces a $g$-wave texture of phonon helicity across its branches, as seen in Fig.~\ref{figure2}(h). At the representative frequency of $2.564\,$THz in Fig.~\ref{figure2}(i), the iso-frequency contour is partitioned by these mirror-protected nodal lines into eight alternating-sign sectors. In the MoSeS monolayer depicted in Fig.~\ref{figure2}(j), the inequivalent Se and S atomic layers break horizontal mirror symmetry $M_z$ and activate finite helicity across the phonon dispersion, as revealed in Fig.~\ref{figure2}(k). Together with threefold rotation $C_3$ and three vertical mirror planes, the even-parity constraint $h(-\mathbf{q})=h(\mathbf{q})$ under $\mathcal{T}$ symmetry enforces an $i$-wave helicity texture, as illustrated by the representative contours at $4.362\,$THz in Fig.~\ref{figure2}(l), where twelve alternating-sign sectors appear along both the inner hexagonal loop and disconnected outer segments.

\begin{figure}[t]
\includegraphics[width=\linewidth]{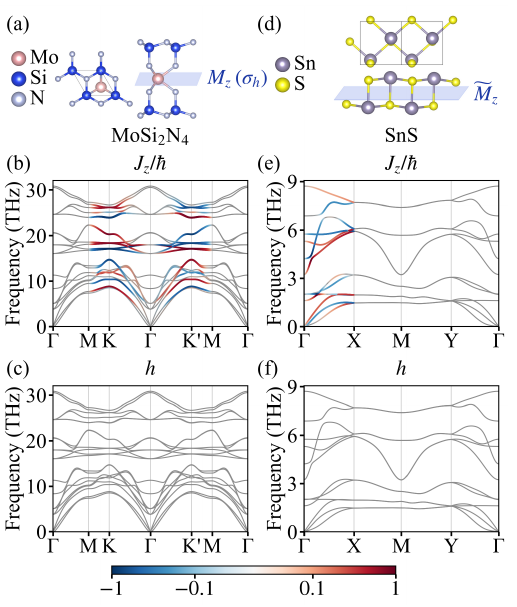}
\caption{\label{figure3}Phonon angular momentum and vanishing helicity in two-dimensional materials. (a)--(c) MoSi$_2$N$_4$ (LG 78, $D_{3h}$) and (d)--(f) SnS (LG 32, $C_{2v}$). (a), (d) Top and side views of the optimized crystal structures. The blue shaded planes indicate the horizontal mirror symmetry $M_z$ in MoSi$_2$N$_4$ and the horizontal glide-mirror symmetry $\widetilde{M}_z$ in SnS. (b), (e) Phonon dispersions color-coded according to the out-of-plane phonon angular momentum $J_z/\hbar$. (c), (f) Corresponding helicity-resolved phonon dispersions, showing vanishing helicity despite the presence of finite phonon angular momentum. Blue and red indicate negative and positive values, respectively.
}
\end{figure}

Crucially, nonzero phonon angular momentum does not imply finite helicity in 2D. Under a horizontal mirror $M_z$ or glide mirror $\widetilde{M}_z$ in Type-II layers, $R=\mathrm{diag}(1,1,-1)$ leaves $\mathbf{q}=(q_x,q_y,0)$ invariant, so Eq.~\eqref{eq:R} yields $\mathbf{J}(\mathbf{q})=(-J_x,-J_y,J_z)$ for nondegenerate modes, enforcing $J_x=J_y=0$ and $h(\mathbf{q})=0$. Microscopically, this symmetry cancels any net out-of-plane orbital tilt arising from phase-shifted $(u_x,u_y)$ and $u_z$ hybridization across mirror-related atoms, while permitting planar elliptical vibrations that carry $J_z$ orthogonal to $\mathbf{q}$. In 3D crystals, by contrast, a general wave vector with $q_z\neq 0$ satisfies $R\mathbf{q}\neq\mathbf{q}$; horizontal reflection then only enforces $h(R\mathbf{q})=-h(\mathbf{q})$, and the finite $q_z$ allows $J_z$ to project onto $\hat{\mathbf{q}}$ to form propagating helical waves. This 2D behavior is verified in MoSi$_2$N$_4$ (LG 78, $D_{3h}$) with $M_z$ in Fig.~\ref{figure3}(a) and SnS (LG 32, $C_{2v}$) with $\widetilde{M}_z$ in Fig.~\ref{figure3}(d). Selected branches in both monolayers carry sizable $J_z$, as shown in Figs.~\ref{figure3}(b) and \ref{figure3}(e), whereas $h(\mathbf{q})$ vanishes identically across the phonon dispersions in Figs.~\ref{figure3}(c) and \ref{figure3}(f).

\begin{figure}[t]
\includegraphics[width=\linewidth]{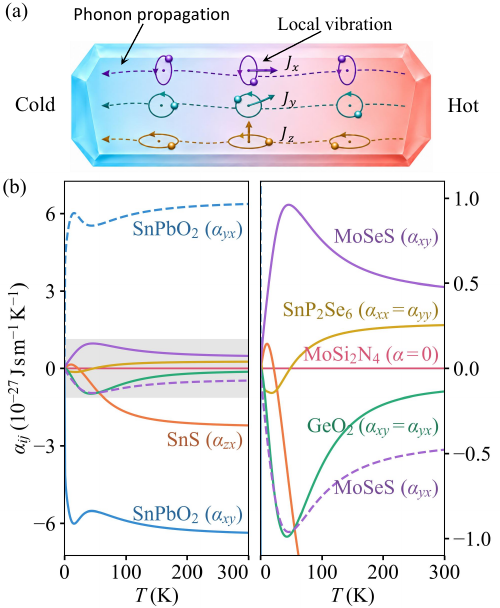}
\caption{\label{figure4}Temperature-dependent phonon angular momentum response tensors. (a) Schematic illustration of the phonon thermal Edelstein effect, in which a temperature gradient drives phonons out of equilibrium, giving rise to a net phonon angular momentum associated with local circular vibrations. (b) The right panel provides an enlarged view of the gray-shaded region in the left panel. The vanishing response of MoSi$_2$N$_4$ is shown alongside the out-of-plane component $\alpha_{zx}$ of SnS, the diagonal components $\alpha_{xx}=\alpha_{yy}$ of SnP$_2$Se$_6$, and the off-diagonal components $\alpha_{xy}=\alpha_{yx}$ of GeO$_2$. For SnPbO2 (MoSeS), solid and dashed curves represent $\alpha_{yx}$ ($\alpha_{xy}$) and $\alpha_{xy}$ ($\alpha_{yx}$), respectively. All other tensor components vanish.}
\end{figure}

\textit{\textcolor{blue}{Symmetry-constrained thermal response of phonon angular momentum.}}---In thermal equilibrium, $\mathbf{J}(-\mathbf{q})=-\mathbf{J}(\mathbf{q})$ enforces zero net phonon angular momentum. An in-plane temperature gradient $\nabla T$ lifts this cancellation by driving a momentum-odd population shift proportional to $\mathbf{v}_{\nu\mathbf{q}}\cdot\nabla T$, inducing a net angular momentum density $\delta\mathcal{J}_i^{\mathrm{2D}}=\sum_{j=x,y}\alpha_{ij}\nabla_j T$ ($i=x,y,z$) known as the phonon thermal Edelstein effect, as shown in Fig.~\ref{figure4}(a). Within the relaxation-time approximation of the Boltzmann transport equation, the $3\times 2$ response tensor reads~\cite{ref57}
\begin{equation}
    \alpha_{ij}(T)=-\frac{1}{A_{\mathrm{cell}}}\sum_{\nu,\mathbf{q}}w_{\mathbf{q}}\tau_{\nu\mathbf{q}}J_{\nu\mathbf{q}}^{i}v_{\nu\mathbf{q}}^{j}\frac{\partial n_{\nu\mathbf{q}}^{0}}{\partial T},
    \label{eq4}
\end{equation}
where $A_{\mathrm{cell}}$ is the primitive-cell area, $\nu$ labels the phonon branches, $w_{\mathbf{q}}$ is the Brillouin-zone integration weight, and $J_{\nu\mathbf{q}}^{i}$, $v_{\nu\mathbf{q}}^{j}$, $\tau_{\nu\mathbf{q}}$, and $n_{\nu\mathbf{q}}^{0}$ denote the mode-resolved angular momentum, group velocity, relaxation time, and Bose--Einstein distribution, respectively.

Under a layer-group operation $\{R|\boldsymbol{\tau}\}$ with $R=\mathrm{diag}(A,\eta)$, the axial vector $\delta\mathcal{J}^{\mathrm{2D}}$ transforms under $\det(R)R$ while the polar vector $\nabla T$ transforms under $A$, requiring $\boldsymbol{\alpha}=\det(R)R\boldsymbol{\alpha}A^{T}$. Using $\det(R)=\eta\det(A)$, this condition separates into constraints on the $2\times 2$ in-plane block $\boldsymbol{\alpha}_{\parallel}$ and the $1\times 2$ out-of-plane row $\boldsymbol{\alpha}_{z}$,
\begin{equation}
    \boldsymbol{\alpha}_{\parallel}=\eta\det(A)A\boldsymbol{\alpha}_{\parallel}A^{T}, \qquad
    \boldsymbol{\alpha}_{z}=\det(A)\boldsymbol{\alpha}_{z}A^{T}.
    \label{eq5}
\end{equation}
Thus, spatial inversion $\mathcal{P}$ ($A=-I_2,\eta=-1$) forbids the entire tensor ($\boldsymbol{\alpha}=0$) in all Type-I groups, whereas horizontal mirror or glide operations ($A=I_2,\eta=-1$) enforce $\boldsymbol{\alpha}_{\parallel}=0$ in Type-II layers while leaving $\boldsymbol{\alpha}_{z}$ governed by the remaining in-plane symmetries $A$. The resulting allowed tensor forms across all 80 layer groups are summarized in SM~\cite{SM}.

First-principles transport calculations on the six representative monolayers confirm these rules in Fig.~\ref{figure4}(b). For the helicity-forbidden Type-II layers, threefold rotation in MoSi$_2$N$_4$ ($D_{3h}$) additionally eliminates $\boldsymbol{\alpha}_z$, giving $\boldsymbol{\alpha}=0$. By contrast, the reduced $C_{2v}$ symmetry of SnS allows an out-of-plane response $\alpha_{zx}$ driven by $\nabla_x T$; thermal activation of higher-frequency branches with opposite $J_z$ reverses its sign near $22\,$K, reaching $-2.21\times10^{-27}\,\mathrm{J\,s\,m^{-1}\,K^{-1}}$ at $300\,$K.
For the helicity-active monolayers, $\boldsymbol{\alpha}_{\parallel}$ directly reflects the $s$-, $d$-, $g$-, and $i$-wave symmetries in Fig.~\ref{figure4}(b). Proper rotations in SnP$_2$Se$_6$ ($D_3$, $s$-wave) preserve the longitudinal coupling $\mathbf{v}_{\nu\mathbf{q}}\cdot\mathbf{J}_{\nu\mathbf{q}}$, yielding an isotropic diagonal response $\alpha_{xx}=\alpha_{yy}$. In GeO$_2$ ($D_{2d}$, $d_{xy}$-wave), improper symmetries forbid diagonal terms and enforce a symmetric quadrupolar response $\alpha_{xy}=\alpha_{yx}$; numerically, the calculated response exhibits a negative peak near $43\,$K before decreasing in magnitude toward $300\,$K. Notably, SnPbO$_2$ ($C_{4v}$, $g$-wave) and MoSeS ($C_{3v}$, $i$-wave) realize purely antisymmetric transverse responses $\alpha_{xy}=-\alpha_{yx}$, reaching $-6.37\times10^{-27}\,\mathrm{J\,s\,m^{-1}\,K^{-1}}$ in SnPbO$_2$ at $300\,$K. Consistent with the sign-reversing $g$- and $i$-wave helicity textures, vertical mirrors cancel the net longitudinal angular momentum along $\nabla T$ ($\alpha_{xx}=\alpha_{yy}=0$), yet preserve the transverse response perpendicular to $\nabla T$ enabled by broken $M_z$.

\textit{\textcolor{blue}{Summary.}}---In summary, we have established a rigorous layer-group framework for true chiral phonons in two dimensions, demonstrating how three-dimensional orbital tilting generates $s$-, $d$-, $g$-, and $i$-wave phonon-helicity textures beyond the conventional planar $J_z$ picture. Combined with first-principles validation across six real monolayers, our symmetry rules for the phonon thermal Edelstein tensor reveal that in-plane angular-momentum generation directly reflects these helicity symmetries, while out-of-plane thermal angular momentum can independently arise in low-symmetry helicity-forbidden crystals. Distinguishing microscopic phonon helicity from macroscopic thermal angular-momentum transport clarifies longstanding ambiguities in 2D chiral phonons, guides momentum-resolved inelastic scattering and magneto-optical experiments, and provides nonmagnetic design principles for 2D phononic and spin-caloritronic devices.

\textit{\textcolor{blue}{Acknowledgments.}}---This work was supported by the National Key Research and Development Program of the Ministry of Science and Technology of China (Grant No. 2025YFA1411303), the National Natural Science Foundation of China (Grant Nos. 92365101, 12595330, 92565103, 12474151, and 12547101), and the Natural Science Foundation of Chongqing (Grant Nos. 2023NSCQ-JQX0024 and CSTB2022NSCQ-MSX0568).

\textit{\textcolor{blue}{Note added.}}---Recently, we have noticed some independent research findings that overlap with our results~\cite{Liu2026}.
\nocite{Kresse1996,Perdew1996,Blochl1994,Kresse1999,Togo2023}
\bibliography{Main}

\begin{thebibliography}{81}%
\makeatletter
\providecommand \@ifxundefined [1]{%
 \@ifx{#1\undefined}
}%
\providecommand \@ifnum [1]{%
 \ifnum #1\expandafter \@firstoftwo
 \else \expandafter \@secondoftwo
 \fi
}%
\providecommand \@ifx [1]{%
 \ifx #1\expandafter \@firstoftwo
 \else \expandafter \@secondoftwo
 \fi
}%
\providecommand \natexlab [1]{#1}%
\providecommand \enquote  [1]{``#1''}%
\providecommand \bibnamefont  [1]{#1}%
\providecommand \bibfnamefont [1]{#1}%
\providecommand \citenamefont [1]{#1}%
\providecommand \href@noop [0]{\@secondoftwo}%
\providecommand \href [0]{\begingroup \@sanitize@url \@href}%
\providecommand \@href[1]{\@@startlink{#1}\@@href}%
\providecommand \@@href[1]{\endgroup#1\@@endlink}%
\providecommand \@sanitize@url [0]{\catcode `\\12\catcode `\$12\catcode
  `\&12\catcode `\#12\catcode `\^12\catcode `\_12\catcode `\%12\relax}%
\providecommand \@@startlink[1]{}%
\providecommand \@@endlink[0]{}%
\providecommand \url  [0]{\begingroup\@sanitize@url \@url }%
\providecommand \@url [1]{\endgroup\@href {#1}{\urlprefix }}%
\providecommand \urlprefix  [0]{URL }%
\providecommand \Eprint [0]{\href }%
\providecommand \doibase [0]{https://doi.org/}%
\providecommand \selectlanguage [0]{\@gobble}%
\providecommand \bibinfo  [0]{\@secondoftwo}%
\providecommand \bibfield  [0]{\@secondoftwo}%
\providecommand \translation [1]{[#1]}%
\providecommand \BibitemOpen [0]{}%
\providecommand \bibitemStop [0]{}%
\providecommand \bibitemNoStop [0]{.\EOS\space}%
\providecommand \EOS [0]{\spacefactor3000\relax}%
\providecommand \BibitemShut  [1]{\csname bibitem#1\endcsname}%
\let\auto@bib@innerbib\@empty
%</preamble>
\bibitem [{\citenamefont {McLellan}(1988)}]{ref1}%
  \BibitemOpen
  \bibfield  {author} {\bibinfo {author} {\bibfnamefont {A.~G.}\ \bibnamefont
  {McLellan}},\ }\bibfield  {title} {\bibinfo {title} {{Angular momentum states
  for phonons and a rotationally invariant development of lattice dynamics}},\
  }\href {https://doi.org/10.1088/0022-3719/21/7/009} {\bibfield  {journal}
  {\bibinfo  {journal} {J. Phys. C: Solid State Phys.}\ }\textbf {\bibinfo
  {volume} {21}},\ \bibinfo {pages} {1177} (\bibinfo {year}
  {1988})}\BibitemShut {NoStop}%
\bibitem [{\citenamefont {Zhang}\ and\ \citenamefont {Niu}(2014)}]{ref2}%
  \BibitemOpen
  \bibfield  {author} {\bibinfo {author} {\bibfnamefont {L.}~\bibnamefont
  {Zhang}}\ and\ \bibinfo {author} {\bibfnamefont {Q.}~\bibnamefont {Niu}},\
  }\bibfield  {title} {\bibinfo {title} {{Angular Momentum of Phonons and the
  Einstein--de Haas Effect}},\ }\href
  {https://doi.org/10.1103/PhysRevLett.112.085503} {\bibfield  {journal}
  {\bibinfo  {journal} {Phys. Rev. Lett.}\ }\textbf {\bibinfo {volume} {112}},\
  \bibinfo {pages} {085503} (\bibinfo {year} {2014})}\BibitemShut {NoStop}%
\bibitem [{\citenamefont {Zhang}\ and\ \citenamefont {Niu}(2015)}]{ref3}%
  \BibitemOpen
  \bibfield  {author} {\bibinfo {author} {\bibfnamefont {L.}~\bibnamefont
  {Zhang}}\ and\ \bibinfo {author} {\bibfnamefont {Q.}~\bibnamefont {Niu}},\
  }\bibfield  {title} {\bibinfo {title} {{Chiral Phonons at High-Symmetry
  Points in Monolayer Hexagonal Lattices}},\ }\href
  {https://doi.org/10.1103/PhysRevLett.115.115502} {\bibfield  {journal}
  {\bibinfo  {journal} {Phys. Rev. Lett.}\ }\textbf {\bibinfo {volume} {115}},\
  \bibinfo {pages} {115502} (\bibinfo {year} {2015})}\BibitemShut {NoStop}%
\bibitem [{\citenamefont {Juraschek}\ \emph {et~al.}(2017)\citenamefont
  {Juraschek}, \citenamefont {Fechner}, \citenamefont {Balatsky},\ and\
  \citenamefont {Spaldin}}]{ref4}%
  \BibitemOpen
  \bibfield  {author} {\bibinfo {author} {\bibfnamefont {D.~M.}\ \bibnamefont
  {Juraschek}}, \bibinfo {author} {\bibfnamefont {M.}~\bibnamefont {Fechner}},
  \bibinfo {author} {\bibfnamefont {A.~V.}\ \bibnamefont {Balatsky}},\ and\
  \bibinfo {author} {\bibfnamefont {N.~A.}\ \bibnamefont {Spaldin}},\
  }\bibfield  {title} {\bibinfo {title} {{Dynamical multiferroicity}},\ }\href
  {https://doi.org/10.1103/PhysRevMaterials.1.014401} {\bibfield  {journal}
  {\bibinfo  {journal} {Phys. Rev. Mater.}\ }\textbf {\bibinfo {volume} {1}},\
  \bibinfo {pages} {014401} (\bibinfo {year} {2017})}\BibitemShut {NoStop}%
\bibitem [{\citenamefont {Zhu}\ \emph {et~al.}(2018)\citenamefont {Zhu},
  \citenamefont {Yi}, \citenamefont {Li}, \citenamefont {Xiao}, \citenamefont
  {Zhang}, \citenamefont {Yang}, \citenamefont {Kaindl}, \citenamefont {Li},
  \citenamefont {Wang},\ and\ \citenamefont {Zhang}}]{ref5}%
  \BibitemOpen
  \bibfield  {author} {\bibinfo {author} {\bibfnamefont {H.}~\bibnamefont
  {Zhu}}, \bibinfo {author} {\bibfnamefont {J.}~\bibnamefont {Yi}}, \bibinfo
  {author} {\bibfnamefont {M.-Y.}\ \bibnamefont {Li}}, \bibinfo {author}
  {\bibfnamefont {J.}~\bibnamefont {Xiao}}, \bibinfo {author} {\bibfnamefont
  {L.}~\bibnamefont {Zhang}}, \bibinfo {author} {\bibfnamefont {C.-W.}\
  \bibnamefont {Yang}}, \bibinfo {author} {\bibfnamefont {R.~A.}\ \bibnamefont
  {Kaindl}}, \bibinfo {author} {\bibfnamefont {L.-J.}\ \bibnamefont {Li}},
  \bibinfo {author} {\bibfnamefont {Y.}~\bibnamefont {Wang}},\ and\ \bibinfo
  {author} {\bibfnamefont {X.}~\bibnamefont {Zhang}},\ }\bibfield  {title}
  {\bibinfo {title} {{Observation of chiral phonons}},\ }\href
  {https://doi.org/10.1126/science.aar2711} {\bibfield  {journal} {\bibinfo
  {journal} {Science}\ }\textbf {\bibinfo {volume} {359}},\ \bibinfo {pages}
  {579} (\bibinfo {year} {2018})}\BibitemShut {NoStop}%
\bibitem [{\citenamefont {Saparov}\ \emph {et~al.}(2022)\citenamefont
  {Saparov}, \citenamefont {Xiong}, \citenamefont {Ren},\ and\ \citenamefont
  {Niu}}]{ref6}%
  \BibitemOpen
  \bibfield  {author} {\bibinfo {author} {\bibfnamefont {D.}~\bibnamefont
  {Saparov}}, \bibinfo {author} {\bibfnamefont {B.}~\bibnamefont {Xiong}},
  \bibinfo {author} {\bibfnamefont {Y.}~\bibnamefont {Ren}},\ and\ \bibinfo
  {author} {\bibfnamefont {Q.}~\bibnamefont {Niu}},\ }\bibfield  {title}
  {\bibinfo {title} {{Lattice dynamics with molecular Berry curvature: Chiral
  optical phonons}},\ }\href {https://doi.org/10.1103/PhysRevB.105.064303}
  {\bibfield  {journal} {\bibinfo  {journal} {Phys. Rev. B}\ }\textbf {\bibinfo
  {volume} {105}},\ \bibinfo {pages} {064303} (\bibinfo {year}
  {2022})}\BibitemShut {NoStop}%
\bibitem [{\citenamefont {Rostami}\ \emph {et~al.}(2022)\citenamefont
  {Rostami}, \citenamefont {Guinea},\ and\ \citenamefont {Cappelluti}}]{ref7}%
  \BibitemOpen
  \bibfield  {author} {\bibinfo {author} {\bibfnamefont {H.}~\bibnamefont
  {Rostami}}, \bibinfo {author} {\bibfnamefont {F.}~\bibnamefont {Guinea}},\
  and\ \bibinfo {author} {\bibfnamefont {E.}~\bibnamefont {Cappelluti}},\
  }\bibfield  {title} {\bibinfo {title} {{Strain-driven chiral phonons in
  two-dimensional hexagonal materials}},\ }\href
  {https://doi.org/10.1103/PhysRevB.105.195431} {\bibfield  {journal} {\bibinfo
   {journal} {Phys. Rev. B}\ }\textbf {\bibinfo {volume} {105}},\ \bibinfo
  {pages} {195431} (\bibinfo {year} {2022})}\BibitemShut {NoStop}%
\bibitem [{\citenamefont {Bonini}\ \emph {et~al.}(2023)\citenamefont {Bonini},
  \citenamefont {Ren}, \citenamefont {Vanderbilt}, \citenamefont {Stengel},
  \citenamefont {Dreyer},\ and\ \citenamefont {Coh}}]{ref8}%
  \BibitemOpen
  \bibfield  {author} {\bibinfo {author} {\bibfnamefont {J.}~\bibnamefont
  {Bonini}}, \bibinfo {author} {\bibfnamefont {S.}~\bibnamefont {Ren}},
  \bibinfo {author} {\bibfnamefont {D.}~\bibnamefont {Vanderbilt}}, \bibinfo
  {author} {\bibfnamefont {M.}~\bibnamefont {Stengel}}, \bibinfo {author}
  {\bibfnamefont {C.~E.}\ \bibnamefont {Dreyer}},\ and\ \bibinfo {author}
  {\bibfnamefont {S.}~\bibnamefont {Coh}},\ }\bibfield  {title} {\bibinfo
  {title} {{Frequency Splitting of Chiral Phonons from Broken Time-Reversal
  Symmetry in CrI$_{3}$}},\ }\href
  {https://doi.org/10.1103/PhysRevLett.130.086701} {\bibfield  {journal}
  {\bibinfo  {journal} {Phys. Rev. Lett.}\ }\textbf {\bibinfo {volume} {130}},\
  \bibinfo {pages} {086701} (\bibinfo {year} {2023})}\BibitemShut {NoStop}%
\bibitem [{\citenamefont {Coh}(2023)}]{ref9}%
  \BibitemOpen
  \bibfield  {author} {\bibinfo {author} {\bibfnamefont {S.}~\bibnamefont
  {Coh}},\ }\bibfield  {title} {\bibinfo {title} {{Classification of materials
  with phonon angular momentum and microscopic origin of angular momentum}},\
  }\href {https://doi.org/10.1103/PhysRevB.108.134307} {\bibfield  {journal}
  {\bibinfo  {journal} {Phys. Rev. B}\ }\textbf {\bibinfo {volume} {108}},\
  \bibinfo {pages} {134307} (\bibinfo {year} {2023})}\BibitemShut {NoStop}%
\bibitem [{\citenamefont {Wang}\ \emph
  {et~al.}(2024{\natexlab{a}})\citenamefont {Wang}, \citenamefont {Sun},
  \citenamefont {Li},\ and\ \citenamefont {Zhang}}]{ref10}%
  \BibitemOpen
  \bibfield  {author} {\bibinfo {author} {\bibfnamefont {T.}~\bibnamefont
  {Wang}}, \bibinfo {author} {\bibfnamefont {H.}~\bibnamefont {Sun}}, \bibinfo
  {author} {\bibfnamefont {X.}~\bibnamefont {Li}},\ and\ \bibinfo {author}
  {\bibfnamefont {L.}~\bibnamefont {Zhang}},\ }\bibfield  {title} {\bibinfo
  {title} {{Chiral Phonons: Prediction, Verification, and Application}},\
  }\href {https://doi.org/10.1021/acs.nanolett.4c00606} {\bibfield  {journal}
  {\bibinfo  {journal} {Nano Lett.}\ }\textbf {\bibinfo {volume} {24}},\
  \bibinfo {pages} {4311} (\bibinfo {year} {2024}{\natexlab{a}})}\BibitemShut
  {NoStop}%
\bibitem [{\citenamefont {Oishi}\ \emph {et~al.}(2024)\citenamefont {Oishi},
  \citenamefont {Fujii},\ and\ \citenamefont {Koreeda}}]{ref11}%
  \BibitemOpen
  \bibfield  {author} {\bibinfo {author} {\bibfnamefont {E.}~\bibnamefont
  {Oishi}}, \bibinfo {author} {\bibfnamefont {Y.}~\bibnamefont {Fujii}},\ and\
  \bibinfo {author} {\bibfnamefont {A.}~\bibnamefont {Koreeda}},\ }\bibfield
  {title} {\bibinfo {title} {{Selective observation of enantiomeric chiral
  phonons in {alpha}-quartz}},\ }\href
  {https://doi.org/10.1103/PhysRevB.109.104306} {\bibfield  {journal} {\bibinfo
   {journal} {Phys. Rev. B}\ }\textbf {\bibinfo {volume} {109}},\ \bibinfo
  {pages} {104306} (\bibinfo {year} {2024})}\BibitemShut {NoStop}%
\bibitem [{\citenamefont {Chen}\ \emph {et~al.}(2024)\citenamefont {Chen},
  \citenamefont {Wang}, \citenamefont {Li},\ and\ \citenamefont
  {Zhang}}]{ref12}%
  \BibitemOpen
  \bibfield  {author} {\bibinfo {author} {\bibfnamefont {H.}~\bibnamefont
  {Chen}}, \bibinfo {author} {\bibfnamefont {H.}~\bibnamefont {Wang}}, \bibinfo
  {author} {\bibfnamefont {H.}~\bibnamefont {Li}},\ and\ \bibinfo {author}
  {\bibfnamefont {L.}~\bibnamefont {Zhang}},\ }\bibfield  {title} {\bibinfo
  {title} {{Chiral phonons induced by adsorption on graphene}},\ }\href
  {https://doi.org/10.1103/PhysRevB.110.184301} {\bibfield  {journal} {\bibinfo
   {journal} {Phys. Rev. B}\ }\textbf {\bibinfo {volume} {110}},\ \bibinfo
  {pages} {184301} (\bibinfo {year} {2024})}\BibitemShut {NoStop}%
\bibitem [{\citenamefont {Zhang}\ \emph
  {et~al.}(2025{\natexlab{a}})\citenamefont {Zhang}, \citenamefont {Liu},
  \citenamefont {Miao},\ and\ \citenamefont {Murakami}}]{ref13}%
  \BibitemOpen
  \bibfield  {author} {\bibinfo {author} {\bibfnamefont {T.}~\bibnamefont
  {Zhang}}, \bibinfo {author} {\bibfnamefont {Y.}~\bibnamefont {Liu}}, \bibinfo
  {author} {\bibfnamefont {H.}~\bibnamefont {Miao}},\ and\ \bibinfo {author}
  {\bibfnamefont {S.}~\bibnamefont {Murakami}},\ }\bibfield  {title} {\bibinfo
  {title} {{Advances in Phonons: From Band Topology to Phonon Chirality}},\
  }\href {https://arxiv.org/abs/2505.06179} {\bibfield  {journal} {\bibinfo
  {journal} {arXiv:2505.06179}\ } (\bibinfo {year}
  {2025}{\natexlab{a}})}\BibitemShut {NoStop}%
\bibitem [{\citenamefont {Suzuki}\ and\ \citenamefont
  {Murakami}(2025)}]{ref14}%
  \BibitemOpen
  \bibfield  {author} {\bibinfo {author} {\bibfnamefont {Y.}~\bibnamefont
  {Suzuki}}\ and\ \bibinfo {author} {\bibfnamefont {S.}~\bibnamefont
  {Murakami}},\ }\bibfield  {title} {\bibinfo {title} {{Disorder-induced slow
  relaxation of phonon polarization}},\ }\href
  {https://doi.org/10.1103/z8wj-f384} {\bibfield  {journal} {\bibinfo
  {journal} {Phys. Rev. Lett.}\ }\textbf {\bibinfo {volume} {135}},\ \bibinfo
  {pages} {046301} (\bibinfo {year} {2025})}\BibitemShut {NoStop}%
\bibitem [{\citenamefont {Chen}\ \emph {et~al.}(2025)\citenamefont {Chen},
  \citenamefont {Qin}, \citenamefont {Zhang}, \citenamefont {Cui},
  \citenamefont {Niu},\ and\ \citenamefont {Zhang}}]{ref15}%
  \BibitemOpen
  \bibfield  {author} {\bibinfo {author} {\bibfnamefont {Y.}~\bibnamefont
  {Chen}}, \bibinfo {author} {\bibfnamefont {W.}~\bibnamefont {Qin}}, \bibinfo
  {author} {\bibfnamefont {S.}~\bibnamefont {Zhang}}, \bibinfo {author}
  {\bibfnamefont {P.}~\bibnamefont {Cui}}, \bibinfo {author} {\bibfnamefont
  {Q.}~\bibnamefont {Niu}},\ and\ \bibinfo {author} {\bibfnamefont
  {Z.}~\bibnamefont {Zhang}},\ }\bibfield  {title} {\bibinfo {title}
  {{Emergence of chiral phonons in two-dimensional kagome lattices harboring
  electronic chirality}},\ }\href {https://doi.org/10.1103/bfll-sdrb}
  {\bibfield  {journal} {\bibinfo  {journal} {Phys. Rev. Lett.}\ }\textbf
  {\bibinfo {volume} {135}},\ \bibinfo {pages} {126608} (\bibinfo {year}
  {2025})}\BibitemShut {NoStop}%
\bibitem [{\citenamefont {Juraschek}\ \emph {et~al.}(2025)\citenamefont
  {Juraschek}, \citenamefont {Geilhufe}, \citenamefont {Zhu}, \citenamefont
  {Basini}, \citenamefont {Baum}, \citenamefont {Baydin}, \citenamefont
  {Chaudhary}, \citenamefont {Fechner}, \citenamefont {Flebus}, \citenamefont
  {Grissonnanche}, \citenamefont {Kirilyuk}, \citenamefont {Lemeshko},
  \citenamefont {Maehrlein}, \citenamefont {Mignolet}, \citenamefont
  {Murakami}, \citenamefont {Niu}, \citenamefont {Nowak}, \citenamefont
  {Romao}, \citenamefont {Rostami}, \citenamefont {Satoh}, \citenamefont
  {Spaldin}, \citenamefont {Ueda},\ and\ \citenamefont {Zhang}}]{ref16}%
  \BibitemOpen
  \bibfield  {author} {\bibinfo {author} {\bibfnamefont {D.~M.}\ \bibnamefont
  {Juraschek}}, \bibinfo {author} {\bibfnamefont {R.~M.}\ \bibnamefont
  {Geilhufe}}, \bibinfo {author} {\bibfnamefont {H.}~\bibnamefont {Zhu}},
  \bibinfo {author} {\bibfnamefont {M.}~\bibnamefont {Basini}}, \bibinfo
  {author} {\bibfnamefont {P.}~\bibnamefont {Baum}}, \bibinfo {author}
  {\bibfnamefont {A.}~\bibnamefont {Baydin}}, \bibinfo {author} {\bibfnamefont
  {S.}~\bibnamefont {Chaudhary}}, \bibinfo {author} {\bibfnamefont
  {M.}~\bibnamefont {Fechner}}, \bibinfo {author} {\bibfnamefont
  {B.}~\bibnamefont {Flebus}}, \bibinfo {author} {\bibfnamefont
  {G.}~\bibnamefont {Grissonnanche}}, \bibinfo {author} {\bibfnamefont {A.~I.}\
  \bibnamefont {Kirilyuk}}, \bibinfo {author} {\bibfnamefont {M.}~\bibnamefont
  {Lemeshko}}, \bibinfo {author} {\bibfnamefont {S.~F.}\ \bibnamefont
  {Maehrlein}}, \bibinfo {author} {\bibfnamefont {M.}~\bibnamefont {Mignolet}},
  \bibinfo {author} {\bibfnamefont {S.}~\bibnamefont {Murakami}}, \bibinfo
  {author} {\bibfnamefont {Q.}~\bibnamefont {Niu}}, \bibinfo {author}
  {\bibfnamefont {U.}~\bibnamefont {Nowak}}, \bibinfo {author} {\bibfnamefont
  {C.~P.}\ \bibnamefont {Romao}}, \bibinfo {author} {\bibfnamefont
  {H.}~\bibnamefont {Rostami}}, \bibinfo {author} {\bibfnamefont
  {T.}~\bibnamefont {Satoh}}, \bibinfo {author} {\bibfnamefont {N.~A.}\
  \bibnamefont {Spaldin}}, \bibinfo {author} {\bibfnamefont {H.}~\bibnamefont
  {Ueda}},\ and\ \bibinfo {author} {\bibfnamefont {L.}~\bibnamefont {Zhang}},\
  }\bibfield  {title} {\bibinfo {title} {{Chiral phonons}},\ }\href
  {https://doi.org/10.1038/s41567-025-03001-9} {\bibfield  {journal} {\bibinfo
  {journal} {Nat. Phys.}\ }\textbf {\bibinfo {volume} {21}},\ \bibinfo {pages}
  {1532} (\bibinfo {year} {2025})}\BibitemShut {NoStop}%
\bibitem [{\citenamefont {Wei{\ss{}}enhofer}\ \emph {et~al.}(2025)\citenamefont
  {Wei{\ss{}}enhofer}, \citenamefont {Rieger}, \citenamefont {Mrudul},
  \citenamefont {Mikadze}, \citenamefont {Nowak},\ and\ \citenamefont
  {Oppeneer}}]{ref17}%
  \BibitemOpen
  \bibfield  {author} {\bibinfo {author} {\bibfnamefont {M.}~\bibnamefont
  {Wei{\ss{}}enhofer}}, \bibinfo {author} {\bibfnamefont {P.}~\bibnamefont
  {Rieger}}, \bibinfo {author} {\bibfnamefont {M.~S.}\ \bibnamefont {Mrudul}},
  \bibinfo {author} {\bibfnamefont {L.}~\bibnamefont {Mikadze}}, \bibinfo
  {author} {\bibfnamefont {U.}~\bibnamefont {Nowak}},\ and\ \bibinfo {author}
  {\bibfnamefont {P.~M.}\ \bibnamefont {Oppeneer}},\ }\bibfield  {title}
  {\bibinfo {title} {{Chiral Phonons Arising from Chirality-Selective
  Magnon-Phonon Coupling}},\ }\href {https://doi.org/10.1103/j7bs-2zbx}
  {\bibfield  {journal} {\bibinfo  {journal} {Phys. Rev. Lett.}\ }\textbf
  {\bibinfo {volume} {135}},\ \bibinfo {pages} {216701} (\bibinfo {year}
  {2025})}\BibitemShut {NoStop}%
\bibitem [{\citenamefont {Yaniv}\ and\ \citenamefont
  {Juraschek}(2025)}]{ref18}%
  \BibitemOpen
  \bibfield  {author} {\bibinfo {author} {\bibfnamefont {O.}~\bibnamefont
  {Yaniv}}\ and\ \bibinfo {author} {\bibfnamefont {D.~M.}\ \bibnamefont
  {Juraschek}},\ }\bibfield  {title} {\bibinfo {title} {{Multicolor Phonon
  Excitation in Terahertz Cavities}},\ }\href
  {https://doi.org/10.1103/fwr7-6jj6} {\bibfield  {journal} {\bibinfo
  {journal} {Phys. Rev. Lett.}\ }\textbf {\bibinfo {volume} {135}},\ \bibinfo
  {pages} {246901} (\bibinfo {year} {2025})}\BibitemShut {NoStop}%
\bibitem [{\citenamefont {Wang}\ \emph
  {et~al.}(2025{\natexlab{a}})\citenamefont {Wang}, \citenamefont {Xu},
  \citenamefont {Liu}, \citenamefont {Wang}, \citenamefont {Zhang},\ and\
  \citenamefont {Zhang}}]{ref19}%
  \BibitemOpen
  \bibfield  {author} {\bibinfo {author} {\bibfnamefont {F.}~\bibnamefont
  {Wang}}, \bibinfo {author} {\bibfnamefont {J.}~\bibnamefont {Xu}}, \bibinfo
  {author} {\bibfnamefont {X.}~\bibnamefont {Liu}}, \bibinfo {author}
  {\bibfnamefont {H.}~\bibnamefont {Wang}}, \bibinfo {author} {\bibfnamefont
  {L.}~\bibnamefont {Zhang}},\ and\ \bibinfo {author} {\bibfnamefont
  {H.}~\bibnamefont {Zhang}},\ }\bibfield  {title} {\bibinfo {title}
  {{Alteraxial phonons in collinear magnets}},\ }\href
  {https://arxiv.org/abs/2512.07518} {\bibfield  {journal} {\bibinfo  {journal}
  {arXiv:2512.07518}\ } (\bibinfo {year} {2025}{\natexlab{a}})}\BibitemShut
  {NoStop}%
\bibitem [{\citenamefont {Bao}\ \emph {et~al.}(2026)\citenamefont {Bao},
  \citenamefont {Liao}, \citenamefont {Huang}, \citenamefont {Shangguan},
  \citenamefont {Ma}, \citenamefont {Zhang}, \citenamefont {Cheng},
  \citenamefont {Xu}, \citenamefont {Song}, \citenamefont {Dong}, \citenamefont
  {Wu}, \citenamefont {Kajimoto}, \citenamefont {Nakamura}, \citenamefont
  {Fennell}, \citenamefont {Khalyavin},\ and\ \citenamefont {Wen}}]{ref20}%
  \BibitemOpen
  \bibfield  {author} {\bibinfo {author} {\bibfnamefont {S.}~\bibnamefont
  {Bao}}, \bibinfo {author} {\bibfnamefont {J.}~\bibnamefont {Liao}}, \bibinfo
  {author} {\bibfnamefont {Z.}~\bibnamefont {Huang}}, \bibinfo {author}
  {\bibfnamefont {Y.}~\bibnamefont {Shangguan}}, \bibinfo {author}
  {\bibfnamefont {Z.}~\bibnamefont {Ma}}, \bibinfo {author} {\bibfnamefont
  {B.}~\bibnamefont {Zhang}}, \bibinfo {author} {\bibfnamefont
  {S.}~\bibnamefont {Cheng}}, \bibinfo {author} {\bibfnamefont
  {H.}~\bibnamefont {Xu}}, \bibinfo {author} {\bibfnamefont {Z.}~\bibnamefont
  {Song}}, \bibinfo {author} {\bibfnamefont {S.}~\bibnamefont {Dong}}, \bibinfo
  {author} {\bibfnamefont {M.}~\bibnamefont {Wu}}, \bibinfo {author}
  {\bibfnamefont {R.}~\bibnamefont {Kajimoto}}, \bibinfo {author}
  {\bibfnamefont {M.}~\bibnamefont {Nakamura}}, \bibinfo {author}
  {\bibfnamefont {T.}~\bibnamefont {Fennell}}, \bibinfo {author} {\bibfnamefont
  {D.}~\bibnamefont {Khalyavin}},\ and\ \bibinfo {author} {\bibfnamefont
  {J.}~\bibnamefont {Wen}},\ }\bibfield  {title} {\bibinfo {title} {{Magnetic
  signature of chiral phonons revealed by neutron spectroscopy in ferrimagnetic
  Fe$_{1.75}$Zn$_{0.25}$Mo$_{3}$O$_{8}$}},\ }\href
  {https://doi.org/10.1103/pq5m-32wj} {\bibfield  {journal} {\bibinfo
  {journal} {Phys. Rev. Lett.}\ }\textbf {\bibinfo {volume} {136}},\ \bibinfo
  {pages} {096502} (\bibinfo {year} {2026})}\BibitemShut {NoStop}%
\bibitem [{\citenamefont {Bendin}\ \emph {et~al.}(2026)\citenamefont {Bendin},
  \citenamefont {Mook}, \citenamefont {Mertig},\ and\ \citenamefont
  {Neumann}}]{ref21}%
  \BibitemOpen
  \bibfield  {author} {\bibinfo {author} {\bibfnamefont {H.}~\bibnamefont
  {Bendin}}, \bibinfo {author} {\bibfnamefont {A.}~\bibnamefont {Mook}},
  \bibinfo {author} {\bibfnamefont {I.}~\bibnamefont {Mertig}},\ and\ \bibinfo
  {author} {\bibfnamefont {R.~R.}\ \bibnamefont {Neumann}},\ }\bibfield
  {title} {\bibinfo {title} {{$D$-Wave Phonon Angular Momentum Texture in
  Altermagnets by Magnon-Phonon Hybridization}},\ }\href
  {https://doi.org/10.1103/r43h-ch8r} {\bibfield  {journal} {\bibinfo
  {journal} {Phys. Rev. Lett.}\ }\textbf {\bibinfo {volume} {137}},\ \bibinfo
  {pages} {056701} (\bibinfo {year} {2026})}\BibitemShut {NoStop}%
\bibitem [{\citenamefont {Sun}\ \emph {et~al.}(2026)\citenamefont {Sun},
  \citenamefont {Wang}, \citenamefont {Chen}, \citenamefont {Wang},
  \citenamefont {Li}, \citenamefont {Chen},\ and\ \citenamefont
  {Zhang}}]{ref22}%
  \BibitemOpen
  \bibfield  {author} {\bibinfo {author} {\bibfnamefont {H.}~\bibnamefont
  {Sun}}, \bibinfo {author} {\bibfnamefont {T.}~\bibnamefont {Wang}}, \bibinfo
  {author} {\bibfnamefont {Z.}~\bibnamefont {Chen}}, \bibinfo {author}
  {\bibfnamefont {Y.}~\bibnamefont {Wang}}, \bibinfo {author} {\bibfnamefont
  {X.}~\bibnamefont {Li}}, \bibinfo {author} {\bibfnamefont {H.}~\bibnamefont
  {Chen}},\ and\ \bibinfo {author} {\bibfnamefont {L.}~\bibnamefont {Zhang}},\
  }\bibfield  {title} {\bibinfo {title} {{The rise of chiral phononics: From
  fundamental concepts to emergent quasiparticle interactions}},\ }\href
  {https://doi.org/10.1016/j.physrep.2026.07.002} {\bibfield  {journal}
  {\bibinfo  {journal} {Phys. Rep.}\ }\textbf {\bibinfo {volume} {1195}},\
  \bibinfo {pages} {1} (\bibinfo {year} {2026})}\BibitemShut {NoStop}%
\bibitem [{\citenamefont {Nova}\ \emph {et~al.}(2017)\citenamefont {Nova},
  \citenamefont {Cartella}, \citenamefont {Cantaluppi}, \citenamefont
  {F{\"{o}}rst}, \citenamefont {Bossini}, \citenamefont {Mikhaylovskiy},
  \citenamefont {Kimel}, \citenamefont {Merlin},\ and\ \citenamefont
  {Cavalleri}}]{ref23}%
  \BibitemOpen
  \bibfield  {author} {\bibinfo {author} {\bibfnamefont {T.~F.}\ \bibnamefont
  {Nova}}, \bibinfo {author} {\bibfnamefont {A.}~\bibnamefont {Cartella}},
  \bibinfo {author} {\bibfnamefont {A.}~\bibnamefont {Cantaluppi}}, \bibinfo
  {author} {\bibfnamefont {M.}~\bibnamefont {F{\"{o}}rst}}, \bibinfo {author}
  {\bibfnamefont {D.}~\bibnamefont {Bossini}}, \bibinfo {author} {\bibfnamefont
  {R.~V.}\ \bibnamefont {Mikhaylovskiy}}, \bibinfo {author} {\bibfnamefont
  {A.~V.}\ \bibnamefont {Kimel}}, \bibinfo {author} {\bibfnamefont
  {R.}~\bibnamefont {Merlin}},\ and\ \bibinfo {author} {\bibfnamefont
  {A.}~\bibnamefont {Cavalleri}},\ }\bibfield  {title} {\bibinfo {title} {{An
  effective magnetic field from optically driven phonons}},\ }\href
  {https://doi.org/10.1038/nphys3925} {\bibfield  {journal} {\bibinfo
  {journal} {Nat. Phys.}\ }\textbf {\bibinfo {volume} {13}},\ \bibinfo {pages}
  {132} (\bibinfo {year} {2017})}\BibitemShut {NoStop}%
\bibitem [{\citenamefont {Juraschek}\ and\ \citenamefont
  {Spaldin}(2019)}]{ref24}%
  \BibitemOpen
  \bibfield  {author} {\bibinfo {author} {\bibfnamefont {D.~M.}\ \bibnamefont
  {Juraschek}}\ and\ \bibinfo {author} {\bibfnamefont {N.~A.}\ \bibnamefont
  {Spaldin}},\ }\bibfield  {title} {\bibinfo {title} {{Orbital magnetic moments
  of phonons}},\ }\href {https://doi.org/10.1103/PhysRevMaterials.3.064405}
  {\bibfield  {journal} {\bibinfo  {journal} {Phys. Rev. Mater.}\ }\textbf
  {\bibinfo {volume} {3}},\ \bibinfo {pages} {064405} (\bibinfo {year}
  {2019})}\BibitemShut {NoStop}%
\bibitem [{\citenamefont {Cheng}\ \emph {et~al.}(2020)\citenamefont {Cheng},
  \citenamefont {Schumann}, \citenamefont {Wang}, \citenamefont {Zhang},
  \citenamefont {Barbalas}, \citenamefont {Stemmer},\ and\ \citenamefont
  {Armitage}}]{ref25}%
  \BibitemOpen
  \bibfield  {author} {\bibinfo {author} {\bibfnamefont {B.}~\bibnamefont
  {Cheng}}, \bibinfo {author} {\bibfnamefont {T.}~\bibnamefont {Schumann}},
  \bibinfo {author} {\bibfnamefont {Y.}~\bibnamefont {Wang}}, \bibinfo {author}
  {\bibfnamefont {X.}~\bibnamefont {Zhang}}, \bibinfo {author} {\bibfnamefont
  {D.}~\bibnamefont {Barbalas}}, \bibinfo {author} {\bibfnamefont
  {S.}~\bibnamefont {Stemmer}},\ and\ \bibinfo {author} {\bibfnamefont {N.~P.}\
  \bibnamefont {Armitage}},\ }\bibfield  {title} {\bibinfo {title} {{A Large
  Effective Phonon Magnetic Moment in a Dirac Semimetal}},\ }\href
  {https://doi.org/10.1021/acs.nanolett.0c01983} {\bibfield  {journal}
  {\bibinfo  {journal} {Nano Lett.}\ }\textbf {\bibinfo {volume} {20}},\
  \bibinfo {pages} {5991} (\bibinfo {year} {2020})}\BibitemShut {NoStop}%
\bibitem [{\citenamefont {Ren}\ \emph {et~al.}(2021)\citenamefont {Ren},
  \citenamefont {Xiao}, \citenamefont {Saparov},\ and\ \citenamefont
  {Niu}}]{ref26}%
  \BibitemOpen
  \bibfield  {author} {\bibinfo {author} {\bibfnamefont {Y.}~\bibnamefont
  {Ren}}, \bibinfo {author} {\bibfnamefont {C.}~\bibnamefont {Xiao}}, \bibinfo
  {author} {\bibfnamefont {D.}~\bibnamefont {Saparov}},\ and\ \bibinfo {author}
  {\bibfnamefont {Q.}~\bibnamefont {Niu}},\ }\bibfield  {title} {\bibinfo
  {title} {{Phonon Magnetic Moment from Electronic Topological
  Magnetization}},\ }\href {https://doi.org/10.1103/PhysRevLett.127.186403}
  {\bibfield  {journal} {\bibinfo  {journal} {Phys. Rev. Lett.}\ }\textbf
  {\bibinfo {volume} {127}},\ \bibinfo {pages} {186403} (\bibinfo {year}
  {2021})}\BibitemShut {NoStop}%
\bibitem [{\citenamefont {Juraschek}\ \emph {et~al.}(2022)\citenamefont
  {Juraschek}, \citenamefont {Neuman},\ and\ \citenamefont {Narang}}]{ref27}%
  \BibitemOpen
  \bibfield  {author} {\bibinfo {author} {\bibfnamefont {D.~M.}\ \bibnamefont
  {Juraschek}}, \bibinfo {author} {\bibfnamefont {T.}~\bibnamefont {Neuman}},\
  and\ \bibinfo {author} {\bibfnamefont {P.}~\bibnamefont {Narang}},\
  }\bibfield  {title} {\bibinfo {title} {{Giant effective magnetic fields from
  optically driven chiral phonons in $4f$ paramagnets}},\ }\href
  {https://doi.org/10.1103/PhysRevResearch.4.013129} {\bibfield  {journal}
  {\bibinfo  {journal} {Phys. Rev. Res.}\ }\textbf {\bibinfo {volume} {4}},\
  \bibinfo {pages} {013129} (\bibinfo {year} {2022})}\BibitemShut {NoStop}%
\bibitem [{\citenamefont {Geilhufe}\ and\ \citenamefont
  {Hergert}(2023)}]{ref28}%
  \BibitemOpen
  \bibfield  {author} {\bibinfo {author} {\bibfnamefont {R.~M.}\ \bibnamefont
  {Geilhufe}}\ and\ \bibinfo {author} {\bibfnamefont {W.}~\bibnamefont
  {Hergert}},\ }\bibfield  {title} {\bibinfo {title} {{Electron magnetic moment
  of transient chiral phonons in {KTaO}$_3$}},\ }\href
  {https://doi.org/10.1103/PhysRevB.107.L020406} {\bibfield  {journal}
  {\bibinfo  {journal} {Phys. Rev. B}\ }\textbf {\bibinfo {volume} {107}},\
  \bibinfo {pages} {L020406} (\bibinfo {year} {2023})}\BibitemShut {NoStop}%
\bibitem [{\citenamefont {Zhang}\ \emph {et~al.}(2023)\citenamefont {Zhang},
  \citenamefont {Ren}, \citenamefont {Wang}, \citenamefont {Cao},\ and\
  \citenamefont {Xiao}}]{ref29}%
  \BibitemOpen
  \bibfield  {author} {\bibinfo {author} {\bibfnamefont {X.-W.}\ \bibnamefont
  {Zhang}}, \bibinfo {author} {\bibfnamefont {Y.}~\bibnamefont {Ren}}, \bibinfo
  {author} {\bibfnamefont {C.}~\bibnamefont {Wang}}, \bibinfo {author}
  {\bibfnamefont {T.}~\bibnamefont {Cao}},\ and\ \bibinfo {author}
  {\bibfnamefont {D.}~\bibnamefont {Xiao}},\ }\bibfield  {title} {\bibinfo
  {title} {{Gate-Tunable Phonon Magnetic Moment in Bilayer Graphene}},\ }\href
  {https://doi.org/10.1103/PhysRevLett.130.226302} {\bibfield  {journal}
  {\bibinfo  {journal} {Phys. Rev. Lett.}\ }\textbf {\bibinfo {volume} {130}},\
  \bibinfo {pages} {226302} (\bibinfo {year} {2023})}\BibitemShut {NoStop}%
\bibitem [{\citenamefont {Tang}\ \emph {et~al.}(2024)\citenamefont {Tang},
  \citenamefont {Ye}, \citenamefont {Nnokwe}, \citenamefont {Fang},
  \citenamefont {Xiang}, \citenamefont {Mahjouri-Samani}, \citenamefont
  {Smirnov}, \citenamefont {Yang}, \citenamefont {Wang}, \citenamefont {Zhang},
  \citenamefont {He},\ and\ \citenamefont {Jin}}]{ref30}%
  \BibitemOpen
  \bibfield  {author} {\bibinfo {author} {\bibfnamefont {C.}~\bibnamefont
  {Tang}}, \bibinfo {author} {\bibfnamefont {G.}~\bibnamefont {Ye}}, \bibinfo
  {author} {\bibfnamefont {C.}~\bibnamefont {Nnokwe}}, \bibinfo {author}
  {\bibfnamefont {M.}~\bibnamefont {Fang}}, \bibinfo {author} {\bibfnamefont
  {L.}~\bibnamefont {Xiang}}, \bibinfo {author} {\bibfnamefont
  {M.}~\bibnamefont {Mahjouri-Samani}}, \bibinfo {author} {\bibfnamefont
  {D.}~\bibnamefont {Smirnov}}, \bibinfo {author} {\bibfnamefont {E.-H.}\
  \bibnamefont {Yang}}, \bibinfo {author} {\bibfnamefont {T.}~\bibnamefont
  {Wang}}, \bibinfo {author} {\bibfnamefont {L.}~\bibnamefont {Zhang}},
  \bibinfo {author} {\bibfnamefont {R.}~\bibnamefont {He}},\ and\ \bibinfo
  {author} {\bibfnamefont {W.}~\bibnamefont {Jin}},\ }\bibfield  {title}
  {\bibinfo {title} {{Exciton-activated effective phonon magnetic moment in
  monolayer ${\mathrm{MoS}}_{2}$}},\ }\href
  {https://doi.org/10.1103/PhysRevB.109.155426} {\bibfield  {journal} {\bibinfo
   {journal} {Phys. Rev. B}\ }\textbf {\bibinfo {volume} {109}},\ \bibinfo
  {pages} {155426} (\bibinfo {year} {2024})}\BibitemShut {NoStop}%
\bibitem [{\citenamefont {Wang}\ \emph
  {et~al.}(2024{\natexlab{b}})\citenamefont {Wang}, \citenamefont {Long},\ and\
  \citenamefont {Wang}}]{ref31}%
  \BibitemOpen
  \bibfield  {author} {\bibinfo {author} {\bibfnamefont {Q.}~\bibnamefont
  {Wang}}, \bibinfo {author} {\bibfnamefont {M.-Q.}\ \bibnamefont {Long}},\
  and\ \bibinfo {author} {\bibfnamefont {Y.-P.}\ \bibnamefont {Wang}},\
  }\bibfield  {title} {\bibinfo {title} {{Magnetic moments of chiral phonons
  induced by coupling with magnons}},\ }\href
  {https://doi.org/10.1103/PhysRevB.110.024423} {\bibfield  {journal} {\bibinfo
   {journal} {Phys. Rev. B}\ }\textbf {\bibinfo {volume} {110}},\ \bibinfo
  {pages} {024423} (\bibinfo {year} {2024}{\natexlab{b}})}\BibitemShut
  {NoStop}%
\bibitem [{\citenamefont {Xue}\ \emph {et~al.}(2025)\citenamefont {Xue},
  \citenamefont {Qiao}, \citenamefont {Gao},\ and\ \citenamefont
  {Niu}}]{ref32}%
  \BibitemOpen
  \bibfield  {author} {\bibinfo {author} {\bibfnamefont {R.}~\bibnamefont
  {Xue}}, \bibinfo {author} {\bibfnamefont {Z.}~\bibnamefont {Qiao}}, \bibinfo
  {author} {\bibfnamefont {Y.}~\bibnamefont {Gao}},\ and\ \bibinfo {author}
  {\bibfnamefont {Q.}~\bibnamefont {Niu}},\ }\bibfield  {title} {\bibinfo
  {title} {{Extrinsic mechanisms of phonon magnetic moment}},\ }\href
  {https://doi.org/10.1103/6m7v-p99w} {\bibfield  {journal} {\bibinfo
  {journal} {Phys. Rev. Lett.}\ }\textbf {\bibinfo {volume} {135}},\ \bibinfo
  {pages} {106605} (\bibinfo {year} {2025})}\BibitemShut {NoStop}%
\bibitem [{\citenamefont {Wang}\ \emph
  {et~al.}(2025{\natexlab{b}})\citenamefont {Wang}, \citenamefont {Liu},
  \citenamefont {Sun}, \citenamefont {Wang}, \citenamefont {Murakami},
  \citenamefont {Zhang}, \citenamefont {Zhang},\ and\ \citenamefont
  {Xing}}]{ref33}%
  \BibitemOpen
  \bibfield  {author} {\bibinfo {author} {\bibfnamefont {F.}~\bibnamefont
  {Wang}}, \bibinfo {author} {\bibfnamefont {X.}~\bibnamefont {Liu}}, \bibinfo
  {author} {\bibfnamefont {H.}~\bibnamefont {Sun}}, \bibinfo {author}
  {\bibfnamefont {H.}~\bibnamefont {Wang}}, \bibinfo {author} {\bibfnamefont
  {S.}~\bibnamefont {Murakami}}, \bibinfo {author} {\bibfnamefont
  {L.}~\bibnamefont {Zhang}}, \bibinfo {author} {\bibfnamefont
  {H.}~\bibnamefont {Zhang}},\ and\ \bibinfo {author} {\bibfnamefont
  {D.}~\bibnamefont {Xing}},\ }\bibfield  {title} {\bibinfo {title} {{Ab Initio
  Theory of Phonon Magnetic Moment Induced by Electron-Phonon Coupling in
  Magnetic Materials}},\ }\href {https://doi.org/10.1103/tpjd-dh1m} {\bibfield
  {journal} {\bibinfo  {journal} {Phys. Rev. Lett.}\ }\textbf {\bibinfo
  {volume} {135}},\ \bibinfo {pages} {256701} (\bibinfo {year}
  {2025}{\natexlab{b}})}\BibitemShut {NoStop}%
\bibitem [{\citenamefont {Yao}\ \emph {et~al.}(2008)\citenamefont {Yao},
  \citenamefont {Xiao},\ and\ \citenamefont {Niu}}]{ref34}%
  \BibitemOpen
  \bibfield  {author} {\bibinfo {author} {\bibfnamefont {W.}~\bibnamefont
  {Yao}}, \bibinfo {author} {\bibfnamefont {D.}~\bibnamefont {Xiao}},\ and\
  \bibinfo {author} {\bibfnamefont {Q.}~\bibnamefont {Niu}},\ }\bibfield
  {title} {\bibinfo {title} {{Valley-dependent optoelectronics from inversion
  symmetry breaking}},\ }\href {https://doi.org/10.1103/PhysRevB.77.235406}
  {\bibfield  {journal} {\bibinfo  {journal} {Phys. Rev. B}\ }\textbf {\bibinfo
  {volume} {77}},\ \bibinfo {pages} {235406} (\bibinfo {year}
  {2008})}\BibitemShut {NoStop}%
\bibitem [{\citenamefont {Xiao}\ \emph {et~al.}(2012)\citenamefont {Xiao},
  \citenamefont {Liu}, \citenamefont {Feng}, \citenamefont {Xu},\ and\
  \citenamefont {Yao}}]{ref35}%
  \BibitemOpen
  \bibfield  {author} {\bibinfo {author} {\bibfnamefont {D.}~\bibnamefont
  {Xiao}}, \bibinfo {author} {\bibfnamefont {G.-B.}\ \bibnamefont {Liu}},
  \bibinfo {author} {\bibfnamefont {W.}~\bibnamefont {Feng}}, \bibinfo {author}
  {\bibfnamefont {X.}~\bibnamefont {Xu}},\ and\ \bibinfo {author}
  {\bibfnamefont {W.}~\bibnamefont {Yao}},\ }\bibfield  {title} {\bibinfo
  {title} {{Coupled spin and valley physics in monolayers of {MoS}$_2$ and
  other group-{VI} dichalcogenides}},\ }\href
  {https://doi.org/10.1103/PhysRevLett.108.196802} {\bibfield  {journal}
  {\bibinfo  {journal} {Phys. Rev. Lett.}\ }\textbf {\bibinfo {volume} {108}},\
  \bibinfo {pages} {196802} (\bibinfo {year} {2012})}\BibitemShut {NoStop}%
\bibitem [{\citenamefont {Cao}\ \emph {et~al.}(2012)\citenamefont {Cao},
  \citenamefont {Wang}, \citenamefont {Han}, \citenamefont {Ye}, \citenamefont
  {Zhu}, \citenamefont {Shi}, \citenamefont {Niu}, \citenamefont {Tan},
  \citenamefont {Wang}, \citenamefont {Liu},\ and\ \citenamefont
  {Feng}}]{ref36}%
  \BibitemOpen
  \bibfield  {author} {\bibinfo {author} {\bibfnamefont {T.}~\bibnamefont
  {Cao}}, \bibinfo {author} {\bibfnamefont {G.}~\bibnamefont {Wang}}, \bibinfo
  {author} {\bibfnamefont {W.}~\bibnamefont {Han}}, \bibinfo {author}
  {\bibfnamefont {H.}~\bibnamefont {Ye}}, \bibinfo {author} {\bibfnamefont
  {C.}~\bibnamefont {Zhu}}, \bibinfo {author} {\bibfnamefont {J.}~\bibnamefont
  {Shi}}, \bibinfo {author} {\bibfnamefont {Q.}~\bibnamefont {Niu}}, \bibinfo
  {author} {\bibfnamefont {P.}~\bibnamefont {Tan}}, \bibinfo {author}
  {\bibfnamefont {E.}~\bibnamefont {Wang}}, \bibinfo {author} {\bibfnamefont
  {B.}~\bibnamefont {Liu}},\ and\ \bibinfo {author} {\bibfnamefont
  {J.}~\bibnamefont {Feng}},\ }\bibfield  {title} {\bibinfo {title}
  {{Valley-selective circular dichroism of monolayer molybdenum disulphide}},\
  }\href {https://doi.org/10.1038/ncomms1882} {\bibfield  {journal} {\bibinfo
  {journal} {Nat. Commun.}\ }\textbf {\bibinfo {volume} {3}},\ \bibinfo {pages}
  {887} (\bibinfo {year} {2012})}\BibitemShut {NoStop}%
\bibitem [{\citenamefont {Mak}\ \emph {et~al.}(2012)\citenamefont {Mak},
  \citenamefont {He}, \citenamefont {Shan},\ and\ \citenamefont
  {Heinz}}]{ref37}%
  \BibitemOpen
  \bibfield  {author} {\bibinfo {author} {\bibfnamefont {K.~F.}\ \bibnamefont
  {Mak}}, \bibinfo {author} {\bibfnamefont {K.}~\bibnamefont {He}}, \bibinfo
  {author} {\bibfnamefont {J.}~\bibnamefont {Shan}},\ and\ \bibinfo {author}
  {\bibfnamefont {T.~F.}\ \bibnamefont {Heinz}},\ }\bibfield  {title} {\bibinfo
  {title} {{Control of valley polarization in monolayer {MoS}$_2$ by optical
  helicity}},\ }\href {https://doi.org/10.1038/nnano.2012.96} {\bibfield
  {journal} {\bibinfo  {journal} {Nat. Nanotechnol.}\ }\textbf {\bibinfo
  {volume} {7}},\ \bibinfo {pages} {494} (\bibinfo {year} {2012})}\BibitemShut
  {NoStop}%
\bibitem [{\citenamefont {Zeng}\ \emph {et~al.}(2012)\citenamefont {Zeng},
  \citenamefont {Dai}, \citenamefont {Yao}, \citenamefont {Xiao},\ and\
  \citenamefont {Cui}}]{ref38}%
  \BibitemOpen
  \bibfield  {author} {\bibinfo {author} {\bibfnamefont {H.}~\bibnamefont
  {Zeng}}, \bibinfo {author} {\bibfnamefont {J.}~\bibnamefont {Dai}}, \bibinfo
  {author} {\bibfnamefont {W.}~\bibnamefont {Yao}}, \bibinfo {author}
  {\bibfnamefont {D.}~\bibnamefont {Xiao}},\ and\ \bibinfo {author}
  {\bibfnamefont {X.}~\bibnamefont {Cui}},\ }\bibfield  {title} {\bibinfo
  {title} {{Valley polarization in {MoS}$_2$ monolayers by optical pumping}},\
  }\href {https://doi.org/10.1038/nnano.2012.95} {\bibfield  {journal}
  {\bibinfo  {journal} {Nat. Nanotechnol.}\ }\textbf {\bibinfo {volume} {7}},\
  \bibinfo {pages} {490} (\bibinfo {year} {2012})}\BibitemShut {NoStop}%
\bibitem [{\citenamefont {Chen}\ \emph {et~al.}(2019)\citenamefont {Chen},
  \citenamefont {Lu}, \citenamefont {Dubey}, \citenamefont {Yao}, \citenamefont
  {Liu}, \citenamefont {Wang}, \citenamefont {Xiong}, \citenamefont {Zhang},\
  and\ \citenamefont {Srivastava}}]{ref39}%
  \BibitemOpen
  \bibfield  {author} {\bibinfo {author} {\bibfnamefont {X.}~\bibnamefont
  {Chen}}, \bibinfo {author} {\bibfnamefont {X.}~\bibnamefont {Lu}}, \bibinfo
  {author} {\bibfnamefont {S.}~\bibnamefont {Dubey}}, \bibinfo {author}
  {\bibfnamefont {Q.}~\bibnamefont {Yao}}, \bibinfo {author} {\bibfnamefont
  {S.}~\bibnamefont {Liu}}, \bibinfo {author} {\bibfnamefont {X.}~\bibnamefont
  {Wang}}, \bibinfo {author} {\bibfnamefont {Q.}~\bibnamefont {Xiong}},
  \bibinfo {author} {\bibfnamefont {L.}~\bibnamefont {Zhang}},\ and\ \bibinfo
  {author} {\bibfnamefont {A.}~\bibnamefont {Srivastava}},\ }\bibfield  {title}
  {\bibinfo {title} {{Entanglement of single-photons and chiral phonons in
  atomically thin WSe$_2$}},\ }\href
  {https://doi.org/10.1038/s41567-018-0366-7} {\bibfield  {journal} {\bibinfo
  {journal} {Nat. Phys.}\ }\textbf {\bibinfo {volume} {15}},\ \bibinfo {pages}
  {221} (\bibinfo {year} {2019})}\BibitemShut {NoStop}%
\bibitem [{\citenamefont {Cheiwchanchamnangij}\ and\ \citenamefont
  {Lambrecht}(2012)}]{ref40}%
  \BibitemOpen
  \bibfield  {author} {\bibinfo {author} {\bibfnamefont {T.}~\bibnamefont
  {Cheiwchanchamnangij}}\ and\ \bibinfo {author} {\bibfnamefont {W.~R.~L.}\
  \bibnamefont {Lambrecht}},\ }\bibfield  {title} {\bibinfo {title}
  {{Quasiparticle band structure calculation of monolayer, bilayer, and bulk
  {MoS}$_2$}},\ }\href {https://doi.org/10.1103/PhysRevB.85.205302} {\bibfield
  {journal} {\bibinfo  {journal} {Phys. Rev. B}\ }\textbf {\bibinfo {volume}
  {85}},\ \bibinfo {pages} {205302} (\bibinfo {year} {2012})}\BibitemShut
  {NoStop}%
\bibitem [{\citenamefont {Ramasubramaniam}(2012)}]{ref41}%
  \BibitemOpen
  \bibfield  {author} {\bibinfo {author} {\bibfnamefont {A.}~\bibnamefont
  {Ramasubramaniam}},\ }\bibfield  {title} {\bibinfo {title} {{Large excitonic
  effects in monolayers of molybdenum and tungsten dichalcogenides}},\ }\href
  {https://doi.org/10.1103/PhysRevB.86.115409} {\bibfield  {journal} {\bibinfo
  {journal} {Phys. Rev. B}\ }\textbf {\bibinfo {volume} {86}},\ \bibinfo
  {pages} {115409} (\bibinfo {year} {2012})}\BibitemShut {NoStop}%
\bibitem [{\citenamefont {Qiu}\ \emph {et~al.}(2013)\citenamefont {Qiu},
  \citenamefont {da~Jornada},\ and\ \citenamefont {Louie}}]{ref42}%
  \BibitemOpen
  \bibfield  {author} {\bibinfo {author} {\bibfnamefont {D.~Y.}\ \bibnamefont
  {Qiu}}, \bibinfo {author} {\bibfnamefont {F.~H.}\ \bibnamefont
  {da~Jornada}},\ and\ \bibinfo {author} {\bibfnamefont {S.~G.}\ \bibnamefont
  {Louie}},\ }\bibfield  {title} {\bibinfo {title} {{Optical spectrum of
  {MoS}$_2$: Many-body effects and diversity of exciton states}},\ }\href
  {https://doi.org/10.1103/PhysRevLett.111.216805} {\bibfield  {journal}
  {\bibinfo  {journal} {Phys. Rev. Lett.}\ }\textbf {\bibinfo {volume} {111}},\
  \bibinfo {pages} {216805} (\bibinfo {year} {2013})}\BibitemShut {NoStop}%
\bibitem [{\citenamefont {Korm{\'{a}}nyos}\ \emph {et~al.}(2015)\citenamefont
  {Korm{\'{a}}nyos}, \citenamefont {Burkard}, \citenamefont {Gmitra},
  \citenamefont {Fabian}, \citenamefont {Z{\'{o}}lyomi}, \citenamefont
  {Drummond},\ and\ \citenamefont {Fal'ko}}]{ref43}%
  \BibitemOpen
  \bibfield  {author} {\bibinfo {author} {\bibfnamefont {A.}~\bibnamefont
  {Korm{\'{a}}nyos}}, \bibinfo {author} {\bibfnamefont {G.}~\bibnamefont
  {Burkard}}, \bibinfo {author} {\bibfnamefont {M.}~\bibnamefont {Gmitra}},
  \bibinfo {author} {\bibfnamefont {J.}~\bibnamefont {Fabian}}, \bibinfo
  {author} {\bibfnamefont {V.}~\bibnamefont {Z{\'{o}}lyomi}}, \bibinfo {author}
  {\bibfnamefont {N.~D.}\ \bibnamefont {Drummond}},\ and\ \bibinfo {author}
  {\bibfnamefont {V.}~\bibnamefont {Fal'ko}},\ }\bibfield  {title} {\bibinfo
  {title} {{k·p theory for two-dimensional transition metal dichalcogenide
  semiconductors}},\ }\href {https://doi.org/10.1088/2053-1583/2/2/022001}
  {\bibfield  {journal} {\bibinfo  {journal} {2D Mater.}\ }\textbf {\bibinfo
  {volume} {2}},\ \bibinfo {pages} {022001} (\bibinfo {year}
  {2015})}\BibitemShut {NoStop}%
\bibitem [{\citenamefont {Wang}\ \emph {et~al.}(2018)\citenamefont {Wang},
  \citenamefont {Chernikov}, \citenamefont {Glazov}, \citenamefont {Heinz},
  \citenamefont {Marie}, \citenamefont {Amand},\ and\ \citenamefont
  {Urbaszek}}]{ref44}%
  \BibitemOpen
  \bibfield  {author} {\bibinfo {author} {\bibfnamefont {G.}~\bibnamefont
  {Wang}}, \bibinfo {author} {\bibfnamefont {A.}~\bibnamefont {Chernikov}},
  \bibinfo {author} {\bibfnamefont {M.~M.}\ \bibnamefont {Glazov}}, \bibinfo
  {author} {\bibfnamefont {T.~F.}\ \bibnamefont {Heinz}}, \bibinfo {author}
  {\bibfnamefont {X.}~\bibnamefont {Marie}}, \bibinfo {author} {\bibfnamefont
  {T.}~\bibnamefont {Amand}},\ and\ \bibinfo {author} {\bibfnamefont
  {B.}~\bibnamefont {Urbaszek}},\ }\bibfield  {title} {\bibinfo {title}
  {{Colloquium: Excitons in atomically thin transition metal
  dichalcogenides}},\ }\href {https://doi.org/10.1103/RevModPhys.90.021001}
  {\bibfield  {journal} {\bibinfo  {journal} {Rev. Mod. Phys.}\ }\textbf
  {\bibinfo {volume} {90}},\ \bibinfo {pages} {021001} (\bibinfo {year}
  {2018})}\BibitemShut {NoStop}%
\bibitem [{\citenamefont {Liu}\ \emph {et~al.}(2019)\citenamefont {Liu},
  \citenamefont {van Baren}, \citenamefont {Taniguchi}, \citenamefont
  {Watanabe}, \citenamefont {Chang},\ and\ \citenamefont {Lui}}]{ref45}%
  \BibitemOpen
  \bibfield  {author} {\bibinfo {author} {\bibfnamefont {E.}~\bibnamefont
  {Liu}}, \bibinfo {author} {\bibfnamefont {J.}~\bibnamefont {van Baren}},
  \bibinfo {author} {\bibfnamefont {T.}~\bibnamefont {Taniguchi}}, \bibinfo
  {author} {\bibfnamefont {K.}~\bibnamefont {Watanabe}}, \bibinfo {author}
  {\bibfnamefont {Y.-C.}\ \bibnamefont {Chang}},\ and\ \bibinfo {author}
  {\bibfnamefont {C.~H.}\ \bibnamefont {Lui}},\ }\bibfield  {title} {\bibinfo
  {title} {{Valley-selective chiral phonon replicas of dark excitons and trions
  in monolayer $\mathrm{WS}{\mathrm{e}}_{2}$}},\ }\href
  {https://doi.org/10.1103/PhysRevResearch.1.032007} {\bibfield  {journal}
  {\bibinfo  {journal} {Phys. Rev. Res.}\ }\textbf {\bibinfo {volume} {1}},\
  \bibinfo {pages} {032007} (\bibinfo {year} {2019})}\BibitemShut {NoStop}%
\bibitem [{\citenamefont {Tsatsoulis}\ \emph {et~al.}(2016)\citenamefont
  {Tsatsoulis}, \citenamefont {Illg}, \citenamefont {Haag}, \citenamefont
  {Mueller}, \citenamefont {Zhang},\ and\ \citenamefont
  {F{\"{a}}hnle}}]{ref46}%
  \BibitemOpen
  \bibfield  {author} {\bibinfo {author} {\bibfnamefont {T.}~\bibnamefont
  {Tsatsoulis}}, \bibinfo {author} {\bibfnamefont {C.}~\bibnamefont {Illg}},
  \bibinfo {author} {\bibfnamefont {M.}~\bibnamefont {Haag}}, \bibinfo {author}
  {\bibfnamefont {B.~Y.}\ \bibnamefont {Mueller}}, \bibinfo {author}
  {\bibfnamefont {L.}~\bibnamefont {Zhang}},\ and\ \bibinfo {author}
  {\bibfnamefont {M.}~\bibnamefont {F{\"{a}}hnle}},\ }\bibfield  {title}
  {\bibinfo {title} {{Ultrafast demagnetization after femtosecond laser pulses:
  Transfer of angular momentum from the electronic system to magnetoelastic
  spin-phonon modes}},\ }\href {https://doi.org/10.1103/PhysRevB.93.134411}
  {\bibfield  {journal} {\bibinfo  {journal} {Phys. Rev. B}\ }\textbf {\bibinfo
  {volume} {93}},\ \bibinfo {pages} {134411} (\bibinfo {year}
  {2016})}\BibitemShut {NoStop}%
\bibitem [{\citenamefont {Tauchert}\ \emph {et~al.}(2022)\citenamefont
  {Tauchert}, \citenamefont {Volkov}, \citenamefont {Ehberger}, \citenamefont
  {Kazenwadel}, \citenamefont {Evers}, \citenamefont {Lange}, \citenamefont
  {Donges}, \citenamefont {Book}, \citenamefont {Kreuzpaintner}, \citenamefont
  {Nowak},\ and\ \citenamefont {Baum}}]{ref47}%
  \BibitemOpen
  \bibfield  {author} {\bibinfo {author} {\bibfnamefont {S.~R.}\ \bibnamefont
  {Tauchert}}, \bibinfo {author} {\bibfnamefont {M.}~\bibnamefont {Volkov}},
  \bibinfo {author} {\bibfnamefont {D.}~\bibnamefont {Ehberger}}, \bibinfo
  {author} {\bibfnamefont {D.}~\bibnamefont {Kazenwadel}}, \bibinfo {author}
  {\bibfnamefont {M.}~\bibnamefont {Evers}}, \bibinfo {author} {\bibfnamefont
  {H.}~\bibnamefont {Lange}}, \bibinfo {author} {\bibfnamefont
  {A.}~\bibnamefont {Donges}}, \bibinfo {author} {\bibfnamefont
  {A.}~\bibnamefont {Book}}, \bibinfo {author} {\bibfnamefont {W.}~\bibnamefont
  {Kreuzpaintner}}, \bibinfo {author} {\bibfnamefont {U.}~\bibnamefont
  {Nowak}},\ and\ \bibinfo {author} {\bibfnamefont {P.}~\bibnamefont {Baum}},\
  }\bibfield  {title} {\bibinfo {title} {{Polarized phonons carry angular
  momentum in ultrafast demagnetization}},\ }\href
  {https://doi.org/10.1038/s41586-021-04306-4} {\bibfield  {journal} {\bibinfo
  {journal} {Nature}\ }\textbf {\bibinfo {volume} {602}},\ \bibinfo {pages}
  {73} (\bibinfo {year} {2022})}\BibitemShut {NoStop}%
\bibitem [{\citenamefont {Choi}\ \emph {et~al.}(2024)\citenamefont {Choi},
  \citenamefont {Jeong}, \citenamefont {Song}, \citenamefont {Park},
  \citenamefont {Shin}, \citenamefont {Choi},\ and\ \citenamefont
  {Lee}}]{ref48}%
  \BibitemOpen
  \bibfield  {author} {\bibinfo {author} {\bibfnamefont {I.~H.}\ \bibnamefont
  {Choi}}, \bibinfo {author} {\bibfnamefont {S.~G.}\ \bibnamefont {Jeong}},
  \bibinfo {author} {\bibfnamefont {S.}~\bibnamefont {Song}}, \bibinfo {author}
  {\bibfnamefont {S.}~\bibnamefont {Park}}, \bibinfo {author} {\bibfnamefont
  {D.~B.}\ \bibnamefont {Shin}}, \bibinfo {author} {\bibfnamefont {W.~S.}\
  \bibnamefont {Choi}},\ and\ \bibinfo {author} {\bibfnamefont {J.~S.}\
  \bibnamefont {Lee}},\ }\bibfield  {title} {\bibinfo {title} {{Real-time
  dynamics of angular momentum transfer from spin to acoustic chiral phonon in
  oxide heterostructures}},\ }\href
  {https://doi.org/10.1038/s41565-024-01719-w} {\bibfield  {journal} {\bibinfo
  {journal} {Nat. Nanotechnol.}\ }\textbf {\bibinfo {volume} {19}},\ \bibinfo
  {pages} {1277} (\bibinfo {year} {2024})}\BibitemShut {NoStop}%
\bibitem [{\citenamefont {Zhang}\ \emph
  {et~al.}(2025{\natexlab{b}})\citenamefont {Zhang}, \citenamefont
  {Peshcherenko}, \citenamefont {Yang}, \citenamefont {Ward}, \citenamefont
  {Raghuvanshi}, \citenamefont {Lindsay}, \citenamefont {Felser}, \citenamefont
  {Zhang}, \citenamefont {Yan},\ and\ \citenamefont {Miao}}]{ref49}%
  \BibitemOpen
  \bibfield  {author} {\bibinfo {author} {\bibfnamefont {H.}~\bibnamefont
  {Zhang}}, \bibinfo {author} {\bibfnamefont {N.}~\bibnamefont {Peshcherenko}},
  \bibinfo {author} {\bibfnamefont {F.}~\bibnamefont {Yang}}, \bibinfo {author}
  {\bibfnamefont {T.~Z.}\ \bibnamefont {Ward}}, \bibinfo {author}
  {\bibfnamefont {P.}~\bibnamefont {Raghuvanshi}}, \bibinfo {author}
  {\bibfnamefont {L.}~\bibnamefont {Lindsay}}, \bibinfo {author} {\bibfnamefont
  {C.}~\bibnamefont {Felser}}, \bibinfo {author} {\bibfnamefont
  {Y.}~\bibnamefont {Zhang}}, \bibinfo {author} {\bibfnamefont {J.-Q.}\
  \bibnamefont {Yan}},\ and\ \bibinfo {author} {\bibfnamefont {H.}~\bibnamefont
  {Miao}},\ }\bibfield  {title} {\bibinfo {title} {{Measurement of phonon
  angular momentum}},\ }\href {https://doi.org/10.1038/s41567-025-02952-3}
  {\bibfield  {journal} {\bibinfo  {journal} {Nat. Phys.}\ }\textbf {\bibinfo
  {volume} {21}},\ \bibinfo {pages} {1387} (\bibinfo {year}
  {2025}{\natexlab{b}})}\BibitemShut {NoStop}%
\bibitem [{\citenamefont {Yin}\ \emph {et~al.}(2021)\citenamefont {Yin},
  \citenamefont {Ulman}, \citenamefont {Liu}, \citenamefont {Granados~del
  {\'{A}}guila}, \citenamefont {Huang}, \citenamefont {Zhang}, \citenamefont
  {Serra}, \citenamefont {Sedmidubsky}, \citenamefont {Sofer}, \citenamefont
  {Quek},\ and\ \citenamefont {Xiong}}]{ref50}%
  \BibitemOpen
  \bibfield  {author} {\bibinfo {author} {\bibfnamefont {T.}~\bibnamefont
  {Yin}}, \bibinfo {author} {\bibfnamefont {K.~A.}\ \bibnamefont {Ulman}},
  \bibinfo {author} {\bibfnamefont {S.}~\bibnamefont {Liu}}, \bibinfo {author}
  {\bibfnamefont {A.}~\bibnamefont {Granados~del {\'{A}}guila}}, \bibinfo
  {author} {\bibfnamefont {Y.}~\bibnamefont {Huang}}, \bibinfo {author}
  {\bibfnamefont {L.}~\bibnamefont {Zhang}}, \bibinfo {author} {\bibfnamefont
  {M.}~\bibnamefont {Serra}}, \bibinfo {author} {\bibfnamefont
  {D.}~\bibnamefont {Sedmidubsky}}, \bibinfo {author} {\bibfnamefont
  {Z.}~\bibnamefont {Sofer}}, \bibinfo {author} {\bibfnamefont {S.~Y.}\
  \bibnamefont {Quek}},\ and\ \bibinfo {author} {\bibfnamefont
  {Q.}~\bibnamefont {Xiong}},\ }\bibfield  {title} {\bibinfo {title} {{Chiral
  phonons and giant magneto-optical effect in CrBr$_{3}$ 2D magnet}},\ }\href
  {https://doi.org/10.1002/adma.202101618} {\bibfield  {journal} {\bibinfo
  {journal} {Adv. Mater.}\ }\textbf {\bibinfo {volume} {33}},\ \bibinfo {pages}
  {2101618} (\bibinfo {year} {2021})}\BibitemShut {NoStop}%
\bibitem [{\citenamefont {Luo}\ \emph {et~al.}(2023)\citenamefont {Luo},
  \citenamefont {Lin}, \citenamefont {Zhang}, \citenamefont {Chen},
  \citenamefont {Blackert}, \citenamefont {Xu}, \citenamefont {Yakobson},\ and\
  \citenamefont {Zhu}}]{ref51}%
  \BibitemOpen
  \bibfield  {author} {\bibinfo {author} {\bibfnamefont {J.}~\bibnamefont
  {Luo}}, \bibinfo {author} {\bibfnamefont {T.}~\bibnamefont {Lin}}, \bibinfo
  {author} {\bibfnamefont {J.}~\bibnamefont {Zhang}}, \bibinfo {author}
  {\bibfnamefont {X.}~\bibnamefont {Chen}}, \bibinfo {author} {\bibfnamefont
  {E.~R.}\ \bibnamefont {Blackert}}, \bibinfo {author} {\bibfnamefont
  {R.}~\bibnamefont {Xu}}, \bibinfo {author} {\bibfnamefont {B.~I.}\
  \bibnamefont {Yakobson}},\ and\ \bibinfo {author} {\bibfnamefont
  {H.}~\bibnamefont {Zhu}},\ }\bibfield  {title} {\bibinfo {title} {{Large
  Effective Magnetic Fields from Chiral Phonons in Rare-earth Halides}},\
  }\href {https://doi.org/10.1126/science.adi9601} {\bibfield  {journal}
  {\bibinfo  {journal} {Science}\ }\textbf {\bibinfo {volume} {382}},\ \bibinfo
  {pages} {698} (\bibinfo {year} {2023})}\BibitemShut {NoStop}%
\bibitem [{\citenamefont {Hernandez}\ \emph {et~al.}(2023)\citenamefont
  {Hernandez}, \citenamefont {Baydin}, \citenamefont {Chaudhary}, \citenamefont
  {Tay}, \citenamefont {Katayama}, \citenamefont {Takeda}, \citenamefont
  {Nojiri}, \citenamefont {Okazaki}, \citenamefont {Rappl}, \citenamefont
  {Abramof}, \citenamefont {Rodriguez-Vega}, \citenamefont {Fiete},\ and\
  \citenamefont {Kono}}]{ref52}%
  \BibitemOpen
  \bibfield  {author} {\bibinfo {author} {\bibfnamefont {F.~G.~G.}\
  \bibnamefont {Hernandez}}, \bibinfo {author} {\bibfnamefont {A.}~\bibnamefont
  {Baydin}}, \bibinfo {author} {\bibfnamefont {S.}~\bibnamefont {Chaudhary}},
  \bibinfo {author} {\bibfnamefont {F.}~\bibnamefont {Tay}}, \bibinfo {author}
  {\bibfnamefont {I.}~\bibnamefont {Katayama}}, \bibinfo {author}
  {\bibfnamefont {J.}~\bibnamefont {Takeda}}, \bibinfo {author} {\bibfnamefont
  {H.}~\bibnamefont {Nojiri}}, \bibinfo {author} {\bibfnamefont {A.~K.}\
  \bibnamefont {Okazaki}}, \bibinfo {author} {\bibfnamefont {P.~H.~O.}\
  \bibnamefont {Rappl}}, \bibinfo {author} {\bibfnamefont {E.}~\bibnamefont
  {Abramof}}, \bibinfo {author} {\bibfnamefont {M.}~\bibnamefont
  {Rodriguez-Vega}}, \bibinfo {author} {\bibfnamefont {G.~A.}\ \bibnamefont
  {Fiete}},\ and\ \bibinfo {author} {\bibfnamefont {J.}~\bibnamefont {Kono}},\
  }\bibfield  {title} {\bibinfo {title} {{Observation of interplay between
  phonon chirality and electronic band topology}},\ }\href
  {https://doi.org/10.1126/sciadv.adj4074} {\bibfield  {journal} {\bibinfo
  {journal} {Sci. Adv.}\ }\textbf {\bibinfo {volume} {9}},\ \bibinfo {pages}
  {eadj4074} (\bibinfo {year} {2023})}\BibitemShut {NoStop}%
\bibitem [{\citenamefont {Wu}\ \emph {et~al.}(2023)\citenamefont {Wu},
  \citenamefont {Bao}, \citenamefont {Zhou}, \citenamefont {Wang},
  \citenamefont {Sun}, \citenamefont {Wen}, \citenamefont {Wan},\ and\
  \citenamefont {Zhang}}]{ref53}%
  \BibitemOpen
  \bibfield  {author} {\bibinfo {author} {\bibfnamefont {F.}~\bibnamefont
  {Wu}}, \bibinfo {author} {\bibfnamefont {S.}~\bibnamefont {Bao}}, \bibinfo
  {author} {\bibfnamefont {J.}~\bibnamefont {Zhou}}, \bibinfo {author}
  {\bibfnamefont {Y.}~\bibnamefont {Wang}}, \bibinfo {author} {\bibfnamefont
  {J.}~\bibnamefont {Sun}}, \bibinfo {author} {\bibfnamefont {J.}~\bibnamefont
  {Wen}}, \bibinfo {author} {\bibfnamefont {Y.}~\bibnamefont {Wan}},\ and\
  \bibinfo {author} {\bibfnamefont {Q.}~\bibnamefont {Zhang}},\ }\bibfield
  {title} {\bibinfo {title} {{Fluctuation-enhanced phonon magnetic moments in a
  polar antiferromagnet}},\ }\href {https://doi.org/10.1038/s41567-023-02210-4}
  {\bibfield  {journal} {\bibinfo  {journal} {Nat. Phys.}\ }\textbf {\bibinfo
  {volume} {19}},\ \bibinfo {pages} {1868} (\bibinfo {year}
  {2023})}\BibitemShut {NoStop}%
\bibitem [{\citenamefont {Basini}\ \emph {et~al.}(2024)\citenamefont {Basini},
  \citenamefont {Pancaldi}, \citenamefont {Wehinger}, \citenamefont {Udina},
  \citenamefont {Unikandanunni}, \citenamefont {Tadano}, \citenamefont
  {Hoffmann}, \citenamefont {Balatsky},\ and\ \citenamefont {Bonetti}}]{ref54}%
  \BibitemOpen
  \bibfield  {author} {\bibinfo {author} {\bibfnamefont {M.}~\bibnamefont
  {Basini}}, \bibinfo {author} {\bibfnamefont {M.}~\bibnamefont {Pancaldi}},
  \bibinfo {author} {\bibfnamefont {B.}~\bibnamefont {Wehinger}}, \bibinfo
  {author} {\bibfnamefont {M.}~\bibnamefont {Udina}}, \bibinfo {author}
  {\bibfnamefont {V.}~\bibnamefont {Unikandanunni}}, \bibinfo {author}
  {\bibfnamefont {T.}~\bibnamefont {Tadano}}, \bibinfo {author} {\bibfnamefont
  {M.~C.}\ \bibnamefont {Hoffmann}}, \bibinfo {author} {\bibfnamefont {A.~V.}\
  \bibnamefont {Balatsky}},\ and\ \bibinfo {author} {\bibfnamefont
  {S.}~\bibnamefont {Bonetti}},\ }\bibfield  {title} {\bibinfo {title}
  {{Terahertz electric-field-driven dynamical multiferroicity in
  {SrTiO}$_3$}},\ }\href {https://doi.org/10.1038/s41586-024-07175-9}
  {\bibfield  {journal} {\bibinfo  {journal} {Nature}\ }\textbf {\bibinfo
  {volume} {628}},\ \bibinfo {pages} {534} (\bibinfo {year}
  {2024})}\BibitemShut {NoStop}%
\bibitem [{\citenamefont {Davies}\ \emph {et~al.}(2024)\citenamefont {Davies},
  \citenamefont {Fennema}, \citenamefont {Tsukamoto}, \citenamefont
  {Razdolski}, \citenamefont {Kimel},\ and\ \citenamefont {Kirilyuk}}]{ref55}%
  \BibitemOpen
  \bibfield  {author} {\bibinfo {author} {\bibfnamefont {C.~S.}\ \bibnamefont
  {Davies}}, \bibinfo {author} {\bibfnamefont {F.~G.~N.}\ \bibnamefont
  {Fennema}}, \bibinfo {author} {\bibfnamefont {A.}~\bibnamefont {Tsukamoto}},
  \bibinfo {author} {\bibfnamefont {I.}~\bibnamefont {Razdolski}}, \bibinfo
  {author} {\bibfnamefont {A.~V.}\ \bibnamefont {Kimel}},\ and\ \bibinfo
  {author} {\bibfnamefont {A.}~\bibnamefont {Kirilyuk}},\ }\bibfield  {title}
  {\bibinfo {title} {{Phononic Switching of Magnetization by the Ultrafast
  Barnett Effect}},\ }\href {https://doi.org/10.1038/s41586-024-07200-x}
  {\bibfield  {journal} {\bibinfo  {journal} {Nature}\ }\textbf {\bibinfo
  {volume} {628}},\ \bibinfo {pages} {540} (\bibinfo {year}
  {2024})}\BibitemShut {NoStop}%
\bibitem [{\citenamefont {Shabala}\ and\ \citenamefont
  {Geilhufe}(2024)}]{ref56}%
  \BibitemOpen
  \bibfield  {author} {\bibinfo {author} {\bibfnamefont {N.}~\bibnamefont
  {Shabala}}\ and\ \bibinfo {author} {\bibfnamefont {R.~M.}\ \bibnamefont
  {Geilhufe}},\ }\bibfield  {title} {\bibinfo {title} {{Phonon Inverse Faraday
  Effect from Electron-Phonon Coupling}},\ }\href
  {https://doi.org/10.1103/PhysRevLett.133.266702} {\bibfield  {journal}
  {\bibinfo  {journal} {Phys. Rev. Lett.}\ }\textbf {\bibinfo {volume} {133}},\
  \bibinfo {pages} {266702} (\bibinfo {year} {2024})}\BibitemShut {NoStop}%
\bibitem [{\citenamefont {Hamada}\ \emph {et~al.}(2018)\citenamefont {Hamada},
  \citenamefont {Minamitani}, \citenamefont {Hirayama},\ and\ \citenamefont
  {Murakami}}]{ref57}%
  \BibitemOpen
  \bibfield  {author} {\bibinfo {author} {\bibfnamefont {M.}~\bibnamefont
  {Hamada}}, \bibinfo {author} {\bibfnamefont {E.}~\bibnamefont {Minamitani}},
  \bibinfo {author} {\bibfnamefont {M.}~\bibnamefont {Hirayama}},\ and\
  \bibinfo {author} {\bibfnamefont {S.}~\bibnamefont {Murakami}},\ }\bibfield
  {title} {\bibinfo {title} {{Phonon Angular Momentum Induced by the
  Temperature Gradient}},\ }\href
  {https://doi.org/10.1103/PhysRevLett.121.175301} {\bibfield  {journal}
  {\bibinfo  {journal} {Phys. Rev. Lett.}\ }\textbf {\bibinfo {volume} {121}},\
  \bibinfo {pages} {175301} (\bibinfo {year} {2018})}\BibitemShut {NoStop}%
\bibitem [{\citenamefont {Liu}(2022)}]{ref58}%
  \BibitemOpen
  \bibfield  {author} {\bibinfo {author} {\bibfnamefont {C.-X.}\ \bibnamefont
  {Liu}},\ }\bibfield  {title} {\bibinfo {title} {{Probing Nieh-Yan anomaly
  through phonon dynamics in the Kramers-Weyl semimetals of chiral crystals}},\
  }\href {https://doi.org/10.1103/PhysRevB.106.115102} {\bibfield  {journal}
  {\bibinfo  {journal} {Phys. Rev. B}\ }\textbf {\bibinfo {volume} {106}},\
  \bibinfo {pages} {115102} (\bibinfo {year} {2022})}\BibitemShut {NoStop}%
\bibitem [{\citenamefont {Ohe}\ \emph {et~al.}(2024)\citenamefont {Ohe},
  \citenamefont {Shishido}, \citenamefont {Kato}, \citenamefont {Utsumi},
  \citenamefont {Matsuura},\ and\ \citenamefont {Togawa}}]{ref59}%
  \BibitemOpen
  \bibfield  {author} {\bibinfo {author} {\bibfnamefont {K.}~\bibnamefont
  {Ohe}}, \bibinfo {author} {\bibfnamefont {H.}~\bibnamefont {Shishido}},
  \bibinfo {author} {\bibfnamefont {M.}~\bibnamefont {Kato}}, \bibinfo {author}
  {\bibfnamefont {S.}~\bibnamefont {Utsumi}}, \bibinfo {author} {\bibfnamefont
  {H.}~\bibnamefont {Matsuura}},\ and\ \bibinfo {author} {\bibfnamefont
  {Y.}~\bibnamefont {Togawa}},\ }\bibfield  {title} {\bibinfo {title}
  {{Chirality-Induced Selectivity of Phonon Angular Momenta in Chiral Quartz
  Crystals}},\ }\href {https://doi.org/10.1103/PhysRevLett.132.056302}
  {\bibfield  {journal} {\bibinfo  {journal} {Phys. Rev. Lett.}\ }\textbf
  {\bibinfo {volume} {132}},\ \bibinfo {pages} {056302} (\bibinfo {year}
  {2024})}\BibitemShut {NoStop}%
\bibitem [{\citenamefont {Nabei}\ \emph {et~al.}(2026)\citenamefont {Nabei},
  \citenamefont {Yang}, \citenamefont {Sun}, \citenamefont {Jones},
  \citenamefont {Mai}, \citenamefont {Wang}, \citenamefont {Bodin},
  \citenamefont {Pandey}, \citenamefont {Wang}, \citenamefont {Xiong},
  \citenamefont {Comstock}, \citenamefont {Ewing}, \citenamefont {Bingen},
  \citenamefont {Sun}, \citenamefont {Smirnov}, \citenamefont {Zhang},
  \citenamefont {Hoffmann}, \citenamefont {Rao}, \citenamefont {Hu},
  \citenamefont {Vardeny}, \citenamefont {Yan}, \citenamefont {Li},
  \citenamefont {Zhou}, \citenamefont {Liu},\ and\ \citenamefont
  {Sun}}]{ref60}%
  \BibitemOpen
  \bibfield  {author} {\bibinfo {author} {\bibfnamefont {Y.}~\bibnamefont
  {Nabei}}, \bibinfo {author} {\bibfnamefont {C.}~\bibnamefont {Yang}},
  \bibinfo {author} {\bibfnamefont {H.}~\bibnamefont {Sun}}, \bibinfo {author}
  {\bibfnamefont {H.}~\bibnamefont {Jones}}, \bibinfo {author} {\bibfnamefont
  {T.}~\bibnamefont {Mai}}, \bibinfo {author} {\bibfnamefont {T.}~\bibnamefont
  {Wang}}, \bibinfo {author} {\bibfnamefont {R.}~\bibnamefont {Bodin}},
  \bibinfo {author} {\bibfnamefont {B.}~\bibnamefont {Pandey}}, \bibinfo
  {author} {\bibfnamefont {Z.}~\bibnamefont {Wang}}, \bibinfo {author}
  {\bibfnamefont {Y.}~\bibnamefont {Xiong}}, \bibinfo {author} {\bibfnamefont
  {A.~H.}\ \bibnamefont {Comstock}}, \bibinfo {author} {\bibfnamefont
  {B.}~\bibnamefont {Ewing}}, \bibinfo {author} {\bibfnamefont
  {J.}~\bibnamefont {Bingen}}, \bibinfo {author} {\bibfnamefont
  {R.}~\bibnamefont {Sun}}, \bibinfo {author} {\bibfnamefont {D.}~\bibnamefont
  {Smirnov}}, \bibinfo {author} {\bibfnamefont {W.}~\bibnamefont {Zhang}},
  \bibinfo {author} {\bibfnamefont {A.}~\bibnamefont {Hoffmann}}, \bibinfo
  {author} {\bibfnamefont {R.}~\bibnamefont {Rao}}, \bibinfo {author}
  {\bibfnamefont {M.}~\bibnamefont {Hu}}, \bibinfo {author} {\bibfnamefont
  {Z.~V.}\ \bibnamefont {Vardeny}}, \bibinfo {author} {\bibfnamefont
  {B.}~\bibnamefont {Yan}}, \bibinfo {author} {\bibfnamefont {X.}~\bibnamefont
  {Li}}, \bibinfo {author} {\bibfnamefont {J.}~\bibnamefont {Zhou}}, \bibinfo
  {author} {\bibfnamefont {J.}~\bibnamefont {Liu}},\ and\ \bibinfo {author}
  {\bibfnamefont {D.}~\bibnamefont {Sun}},\ }\bibfield  {title} {\bibinfo
  {title} {{Orbital Seebeck effect induced by chiral phonons}},\ }\href
  {https://doi.org/10.1038/s41567-025-03134-x} {\bibfield  {journal} {\bibinfo
  {journal} {Nat. Phys.}\ }\textbf {\bibinfo {volume} {22}},\ \bibinfo {pages}
  {245} (\bibinfo {year} {2026})}\BibitemShut {NoStop}%
\bibitem [{\citenamefont {Zhong}\ \emph {et~al.}(2023)\citenamefont {Zhong},
  \citenamefont {Sun}, \citenamefont {Pan}, \citenamefont {Wang}, \citenamefont
  {Xu}, \citenamefont {Zhang},\ and\ \citenamefont {Zhou}}]{ref61}%
  \BibitemOpen
  \bibfield  {author} {\bibinfo {author} {\bibfnamefont {J.}~\bibnamefont
  {Zhong}}, \bibinfo {author} {\bibfnamefont {H.}~\bibnamefont {Sun}}, \bibinfo
  {author} {\bibfnamefont {Y.}~\bibnamefont {Pan}}, \bibinfo {author}
  {\bibfnamefont {Z.}~\bibnamefont {Wang}}, \bibinfo {author} {\bibfnamefont
  {X.}~\bibnamefont {Xu}}, \bibinfo {author} {\bibfnamefont {L.}~\bibnamefont
  {Zhang}},\ and\ \bibinfo {author} {\bibfnamefont {J.}~\bibnamefont {Zhou}},\
  }\bibfield  {title} {\bibinfo {title} {{Abnormal phonon angular momentum due
  to off-diagonal elements in the density matrix induced by a temperature
  gradient}},\ }\href {https://doi.org/10.1103/physrevb.107.125147} {\bibfield
  {journal} {\bibinfo  {journal} {Phys. Rev. B}\ }\textbf {\bibinfo {volume}
  {107}},\ \bibinfo {pages} {125147} (\bibinfo {year} {2023})}\BibitemShut
  {NoStop}%
\bibitem [{\citenamefont {Naaman}\ \emph {et~al.}(2019)\citenamefont {Naaman},
  \citenamefont {Paltiel},\ and\ \citenamefont {Waldeck}}]{ref62}%
  \BibitemOpen
  \bibfield  {author} {\bibinfo {author} {\bibfnamefont {R.}~\bibnamefont
  {Naaman}}, \bibinfo {author} {\bibfnamefont {Y.}~\bibnamefont {Paltiel}},\
  and\ \bibinfo {author} {\bibfnamefont {D.~H.}\ \bibnamefont {Waldeck}},\
  }\bibfield  {title} {\bibinfo {title} {{Chiral molecules and the electron
  spin}},\ }\href {https://doi.org/10.1038/s41570-019-0087-1} {\bibfield
  {journal} {\bibinfo  {journal} {Nat. Rev. Chem.}\ }\textbf {\bibinfo {volume}
  {3}},\ \bibinfo {pages} {250} (\bibinfo {year} {2019})}\BibitemShut {NoStop}%
\bibitem [{\citenamefont {Kim}\ \emph {et~al.}(2023)\citenamefont {Kim},
  \citenamefont {Vetter}, \citenamefont {Yan}, \citenamefont {Yang},
  \citenamefont {Wang}, \citenamefont {Sun}, \citenamefont {Yang},
  \citenamefont {Comstock}, \citenamefont {Li}, \citenamefont {Zhou},
  \citenamefont {Zhang}, \citenamefont {You}, \citenamefont {Sun},\ and\
  \citenamefont {Liu}}]{ref63}%
  \BibitemOpen
  \bibfield  {author} {\bibinfo {author} {\bibfnamefont {K.}~\bibnamefont
  {Kim}}, \bibinfo {author} {\bibfnamefont {E.}~\bibnamefont {Vetter}},
  \bibinfo {author} {\bibfnamefont {L.}~\bibnamefont {Yan}}, \bibinfo {author}
  {\bibfnamefont {C.}~\bibnamefont {Yang}}, \bibinfo {author} {\bibfnamefont
  {Z.}~\bibnamefont {Wang}}, \bibinfo {author} {\bibfnamefont {R.}~\bibnamefont
  {Sun}}, \bibinfo {author} {\bibfnamefont {Y.}~\bibnamefont {Yang}}, \bibinfo
  {author} {\bibfnamefont {A.~H.}\ \bibnamefont {Comstock}}, \bibinfo {author}
  {\bibfnamefont {X.}~\bibnamefont {Li}}, \bibinfo {author} {\bibfnamefont
  {J.}~\bibnamefont {Zhou}}, \bibinfo {author} {\bibfnamefont {L.}~\bibnamefont
  {Zhang}}, \bibinfo {author} {\bibfnamefont {W.}~\bibnamefont {You}}, \bibinfo
  {author} {\bibfnamefont {D.}~\bibnamefont {Sun}},\ and\ \bibinfo {author}
  {\bibfnamefont {J.}~\bibnamefont {Liu}},\ }\bibfield  {title} {\bibinfo
  {title} {{Chiral-phonon-activated spin {Seebeck} effect}},\ }\href
  {https://doi.org/10.1038/s41563-023-01473-9} {\bibfield  {journal} {\bibinfo
  {journal} {Nat. Mater.}\ }\textbf {\bibinfo {volume} {22}},\ \bibinfo {pages}
  {322} (\bibinfo {year} {2023})}\BibitemShut {NoStop}%
\bibitem [{\citenamefont {Bloom}\ \emph {et~al.}(2024)\citenamefont {Bloom},
  \citenamefont {Paltiel}, \citenamefont {Naaman},\ and\ \citenamefont
  {Waldeck}}]{ref64}%
  \BibitemOpen
  \bibfield  {author} {\bibinfo {author} {\bibfnamefont {B.~P.}\ \bibnamefont
  {Bloom}}, \bibinfo {author} {\bibfnamefont {Y.}~\bibnamefont {Paltiel}},
  \bibinfo {author} {\bibfnamefont {R.}~\bibnamefont {Naaman}},\ and\ \bibinfo
  {author} {\bibfnamefont {D.~H.}\ \bibnamefont {Waldeck}},\ }\bibfield
  {title} {\bibinfo {title} {{Chiral Induced Spin Selectivity}},\ }\href
  {https://doi.org/10.1021/acs.chemrev.3c00661} {\bibfield  {journal} {\bibinfo
   {journal} {Chem. Rev.}\ }\textbf {\bibinfo {volume} {124}},\ \bibinfo
  {pages} {1950} (\bibinfo {year} {2024})}\BibitemShut {NoStop}%
\bibitem [{\citenamefont {Funato}\ \emph {et~al.}(2024)\citenamefont {Funato},
  \citenamefont {Matsuo},\ and\ \citenamefont {Kato}}]{ref65}%
  \BibitemOpen
  \bibfield  {author} {\bibinfo {author} {\bibfnamefont {T.}~\bibnamefont
  {Funato}}, \bibinfo {author} {\bibfnamefont {M.}~\bibnamefont {Matsuo}},\
  and\ \bibinfo {author} {\bibfnamefont {T.}~\bibnamefont {Kato}},\ }\bibfield
  {title} {\bibinfo {title} {{Chirality-Induced Phonon-Spin Conversion at an
  Interface}},\ }\href {https://doi.org/10.1103/PhysRevLett.132.236201}
  {\bibfield  {journal} {\bibinfo  {journal} {Phys. Rev. Lett.}\ }\textbf
  {\bibinfo {volume} {132}},\ \bibinfo {pages} {236201} (\bibinfo {year}
  {2024})}\BibitemShut {NoStop}%
\bibitem [{\citenamefont {Ishito}\ \emph {et~al.}(2023)\citenamefont {Ishito},
  \citenamefont {Mao}, \citenamefont {Kousaka}, \citenamefont {Togawa},
  \citenamefont {Iwasaki}, \citenamefont {Zhang}, \citenamefont {Murakami},
  \citenamefont {Kishine},\ and\ \citenamefont {Satoh}}]{ref67}%
  \BibitemOpen
  \bibfield  {author} {\bibinfo {author} {\bibfnamefont {K.}~\bibnamefont
  {Ishito}}, \bibinfo {author} {\bibfnamefont {H.}~\bibnamefont {Mao}},
  \bibinfo {author} {\bibfnamefont {Y.}~\bibnamefont {Kousaka}}, \bibinfo
  {author} {\bibfnamefont {Y.}~\bibnamefont {Togawa}}, \bibinfo {author}
  {\bibfnamefont {S.}~\bibnamefont {Iwasaki}}, \bibinfo {author} {\bibfnamefont
  {T.}~\bibnamefont {Zhang}}, \bibinfo {author} {\bibfnamefont
  {S.}~\bibnamefont {Murakami}}, \bibinfo {author} {\bibfnamefont {J.-i.}\
  \bibnamefont {Kishine}},\ and\ \bibinfo {author} {\bibfnamefont
  {T.}~\bibnamefont {Satoh}},\ }\bibfield  {title} {\bibinfo {title} {{Truly
  chiral phonons in {$\alpha$-HgS}}},\ }\href
  {https://doi.org/10.1038/s41567-022-01790-x} {\bibfield  {journal} {\bibinfo
  {journal} {Nat. Phys.}\ }\textbf {\bibinfo {volume} {19}},\ \bibinfo {pages}
  {35} (\bibinfo {year} {2023})}\BibitemShut {NoStop}%
\bibitem [{\citenamefont {Ueda}\ \emph {et~al.}(2023)\citenamefont {Ueda},
  \citenamefont {Garc{\'{i}}a-Fern{\'{a}}ndez}, \citenamefont {Agrestini},
  \citenamefont {Romao}, \citenamefont {van~den Brink}, \citenamefont
  {Spaldin}, \citenamefont {Zhou},\ and\ \citenamefont {Staub}}]{ref68}%
  \BibitemOpen
  \bibfield  {author} {\bibinfo {author} {\bibfnamefont {H.}~\bibnamefont
  {Ueda}}, \bibinfo {author} {\bibfnamefont {M.}~\bibnamefont
  {Garc{\'{i}}a-Fern{\'{a}}ndez}}, \bibinfo {author} {\bibfnamefont
  {S.}~\bibnamefont {Agrestini}}, \bibinfo {author} {\bibfnamefont {C.~P.}\
  \bibnamefont {Romao}}, \bibinfo {author} {\bibfnamefont {J.}~\bibnamefont
  {van~den Brink}}, \bibinfo {author} {\bibfnamefont {N.~A.}\ \bibnamefont
  {Spaldin}}, \bibinfo {author} {\bibfnamefont {K.-J.}\ \bibnamefont {Zhou}},\
  and\ \bibinfo {author} {\bibfnamefont {U.}~\bibnamefont {Staub}},\ }\bibfield
   {title} {\bibinfo {title} {{Chiral phonons in quartz probed by {X}-rays}},\
  }\href {https://doi.org/10.1038/s41586-023-06016-5} {\bibfield  {journal}
  {\bibinfo  {journal} {Nature}\ }\textbf {\bibinfo {volume} {618}},\ \bibinfo
  {pages} {946} (\bibinfo {year} {2023})}\BibitemShut {NoStop}%
\bibitem [{\citenamefont {Yang}\ \emph {et~al.}(2026)\citenamefont {Yang},
  \citenamefont {Xiao}, \citenamefont {Mao}, \citenamefont {Li}, \citenamefont
  {Wang}, \citenamefont {Deng}, \citenamefont {Tang}, \citenamefont {Song},
  \citenamefont {Li}, \citenamefont {Yuan}, \citenamefont {Shi},\ and\
  \citenamefont {Xu}}]{ref69}%
  \BibitemOpen
  \bibfield  {author} {\bibinfo {author} {\bibfnamefont {Y.}~\bibnamefont
  {Yang}}, \bibinfo {author} {\bibfnamefont {Z.}~\bibnamefont {Xiao}}, \bibinfo
  {author} {\bibfnamefont {Y.}~\bibnamefont {Mao}}, \bibinfo {author}
  {\bibfnamefont {Z.}~\bibnamefont {Li}}, \bibinfo {author} {\bibfnamefont
  {Z.}~\bibnamefont {Wang}}, \bibinfo {author} {\bibfnamefont {T.}~\bibnamefont
  {Deng}}, \bibinfo {author} {\bibfnamefont {Y.}~\bibnamefont {Tang}}, \bibinfo
  {author} {\bibfnamefont {Z.-D.}\ \bibnamefont {Song}}, \bibinfo {author}
  {\bibfnamefont {Y.}~\bibnamefont {Li}}, \bibinfo {author} {\bibfnamefont
  {H.}~\bibnamefont {Yuan}}, \bibinfo {author} {\bibfnamefont {M.}~\bibnamefont
  {Shi}},\ and\ \bibinfo {author} {\bibfnamefont {Y.}~\bibnamefont {Xu}},\
  }\bibfield  {title} {\bibinfo {title} {{Symmetry-guided catalogue of chiral
  phonon materials}},\ }\href {https://doi.org/10.1038/s41567-026-03260-0}
  {\bibfield  {journal} {\bibinfo  {journal} {Nat. Phys.}\ }\textbf {\bibinfo
  {volume} {22}},\ \bibinfo {pages} {884} (\bibinfo {year} {2026})}\BibitemShut
  {NoStop}%
\bibitem [{\citenamefont {Zhang}\ \emph {et~al.}(2026)\citenamefont {Zhang},
  \citenamefont {Huang}, \citenamefont {Du}, \citenamefont {Ying},
  \citenamefont {Du},\ and\ \citenamefont {Zhang}}]{ref70}%
  \BibitemOpen
  \bibfield  {author} {\bibinfo {author} {\bibfnamefont {S.}~\bibnamefont
  {Zhang}}, \bibinfo {author} {\bibfnamefont {Z.}~\bibnamefont {Huang}},
  \bibinfo {author} {\bibfnamefont {M.}~\bibnamefont {Du}}, \bibinfo {author}
  {\bibfnamefont {T.}~\bibnamefont {Ying}}, \bibinfo {author} {\bibfnamefont
  {L.}~\bibnamefont {Du}},\ and\ \bibinfo {author} {\bibfnamefont
  {T.}~\bibnamefont {Zhang}},\ }\bibfield  {title} {\bibinfo {title}
  {{Comprehensive study of phonon chirality under symmetry constraints}},\
  }\href {https://doi.org/10.1103/gmfc-gx4v} {\bibfield  {journal} {\bibinfo
  {journal} {Phys. Rev. B}\ }\textbf {\bibinfo {volume} {113}},\ \bibinfo
  {pages} {024302} (\bibinfo {year} {2026})}\BibitemShut {NoStop}%
\bibitem [{\citenamefont {Zhang}\ and\ \citenamefont {Murakami}(2022)}]{ref71}%
  \BibitemOpen
  \bibfield  {author} {\bibinfo {author} {\bibfnamefont {T.}~\bibnamefont
  {Zhang}}\ and\ \bibinfo {author} {\bibfnamefont {S.}~\bibnamefont
  {Murakami}},\ }\bibfield  {title} {\bibinfo {title} {{Chiral phonons and
  pseudoangular momentum in nonsymmorphic systems}},\ }\href
  {https://doi.org/10.1103/physrevresearch.4.l012024} {\bibfield  {journal}
  {\bibinfo  {journal} {Phys. Rev. Res.}\ }\textbf {\bibinfo {volume} {4}},\
  \bibinfo {pages} {L012024} (\bibinfo {year} {2022})}\BibitemShut {NoStop}%
\bibitem [{\citenamefont {Barron}(1986)}]{ref73}%
  \BibitemOpen
  \bibfield  {author} {\bibinfo {author} {\bibfnamefont {L.}~\bibnamefont
  {Barron}},\ }\bibfield  {title} {\bibinfo {title} {{True and false chirality
  and parity violation}},\ }\href
  {https://doi.org/10.1016/0009-2614(86)80035-5} {\bibfield  {journal}
  {\bibinfo  {journal} {Chem. Phys. Lett.}\ }\textbf {\bibinfo {volume}
  {123}},\ \bibinfo {pages} {423} (\bibinfo {year} {1986})}\BibitemShut
  {NoStop}%
\bibitem [{\citenamefont {Chen}\ \emph {et~al.}(2018)\citenamefont {Chen},
  \citenamefont {Zhang}, \citenamefont {Niu},\ and\ \citenamefont
  {Zhang}}]{ref77}%
  \BibitemOpen
  \bibfield  {author} {\bibinfo {author} {\bibfnamefont {H.}~\bibnamefont
  {Chen}}, \bibinfo {author} {\bibfnamefont {W.}~\bibnamefont {Zhang}},
  \bibinfo {author} {\bibfnamefont {Q.}~\bibnamefont {Niu}},\ and\ \bibinfo
  {author} {\bibfnamefont {L.}~\bibnamefont {Zhang}},\ }\bibfield  {title}
  {\bibinfo {title} {Chiral phonons in two-dimensional materials},\ }\href
  {https://doi.org/10.1088/2053-1583/aaf292} {\bibfield  {journal} {\bibinfo
  {journal} {2D Materials}\ }\textbf {\bibinfo {volume} {6}},\ \bibinfo {pages}
  {012002} (\bibinfo {year} {2018})}\BibitemShut {NoStop}%
\bibitem [{\citenamefont {de~la Flor}\ \emph {et~al.}(2021)\citenamefont {de~la
  Flor}, \citenamefont {Souvignier}, \citenamefont {Madariaga},\ and\
  \citenamefont {Aroyo}}]{deLaFlor2021}%
  \BibitemOpen
  \bibfield  {author} {\bibinfo {author} {\bibfnamefont {G.}~\bibnamefont
  {de~la Flor}}, \bibinfo {author} {\bibfnamefont {B.}~\bibnamefont
  {Souvignier}}, \bibinfo {author} {\bibfnamefont {G.}~\bibnamefont
  {Madariaga}},\ and\ \bibinfo {author} {\bibfnamefont {M.~I.}\ \bibnamefont
  {Aroyo}},\ }\bibfield  {title} {\bibinfo {title} {{Layer groups:
  {Brillouin}-zone and crystallographic databases on the {Bilbao
  Crystallographic Server}}},\ }\href
  {https://doi.org/10.1107/S205327332100783X} {\bibfield  {journal} {\bibinfo
  {journal} {Acta Crystallogr. A}\ }\textbf {\bibinfo {volume} {77}},\ \bibinfo
  {pages} {559} (\bibinfo {year} {2021})}\BibitemShut {NoStop}%
\bibitem [{\citenamefont {Kopsk{\'y}}\ and\ \citenamefont
  {Litvin}(2010)}]{Kopsky2010}%
  \BibitemOpen
  \bibinfo {editor} {\bibfnamefont {V.}~\bibnamefont {Kopsk{\'y}}}\ and\
  \bibinfo {editor} {\bibfnamefont {D.~B.}\ \bibnamefont {Litvin}},\ eds.,\
  \href {https://doi.org/10.1107/97809553602060000109} {\emph {\bibinfo {title}
  {International Tables for Crystallography, Volume E: Subperiodic Groups}}},\
  \bibinfo {edition} {2nd}\ ed.\ (\bibinfo  {publisher} {Wiley},\ \bibinfo
  {year} {2010})\BibitemShut {NoStop}%
\bibitem [{SM()}]{SM}%
  \BibitemOpen
  \href@noop {} {\bibinfo  {journal} {See the Supplemental Material for
  computational details, optimized lattice parameters and Cartesian phonon
  angular momentum dispersions of the six representative monolayers, and the
  complete symmetry classification of phonon helicity textures and thermal
  angular-momentum response tensors across all 80 layer groups, which includes
  Refs.~\cite{Kresse1996,Perdew1996,Blochl1994,Kresse1999,Togo2023}}\
  }\BibitemShut {NoStop}%
\bibitem [{\citenamefont {Liu}\ \emph {et~al.}(2026)\citenamefont {Liu},
  \citenamefont {Wang},\ and\ \citenamefont {Wang}}]{Liu2026}%
  \BibitemOpen
\bibfield  {journal} {  }\bibfield  {author} {\bibinfo {author} {\bibfnamefont
  {L.}~\bibnamefont {Liu}}, \bibinfo {author} {\bibfnamefont {F.}~\bibnamefont
  {Wang}},\ and\ \bibinfo {author} {\bibfnamefont {H.}~\bibnamefont {Wang}},\
  }\bibfield  {title} {\bibinfo {title} {{Higher-order Angular Momentum
  Transport of Alteraxial Phonons in 2D Magnets}},\ }\href
  {https://arxiv.org/abs/2610.29453} {\bibfield  {journal} {\bibinfo  {journal}
  {arXiv:2610.29453}\ } (\bibinfo {year} {2026})}\BibitemShut {NoStop}%
\bibitem [{\citenamefont {Kresse}\ and\ \citenamefont
  {Furthm{\"{u}}ller}(1996)}]{Kresse1996}%
  \BibitemOpen
  \bibfield  {author} {\bibinfo {author} {\bibfnamefont {G.}~\bibnamefont
  {Kresse}}\ and\ \bibinfo {author} {\bibfnamefont {J.}~\bibnamefont
  {Furthm{\"{u}}ller}},\ }\bibfield  {title} {\bibinfo {title} {{Efficient
  iterative schemes for ab initio total-energy calculations using a plane-wave
  basis set}},\ }\href {https://doi.org/10.1103/PhysRevB.54.11169} {\bibfield
  {journal} {\bibinfo  {journal} {Phys. Rev. B}\ }\textbf {\bibinfo {volume}
  {54}},\ \bibinfo {pages} {11169} (\bibinfo {year} {1996})}\BibitemShut
  {NoStop}%
\bibitem [{\citenamefont {Perdew}\ \emph {et~al.}(1996)\citenamefont {Perdew},
  \citenamefont {Burke},\ and\ \citenamefont {Ernzerhof}}]{Perdew1996}%
  \BibitemOpen
  \bibfield  {author} {\bibinfo {author} {\bibfnamefont {J.~P.}\ \bibnamefont
  {Perdew}}, \bibinfo {author} {\bibfnamefont {K.}~\bibnamefont {Burke}},\ and\
  \bibinfo {author} {\bibfnamefont {M.}~\bibnamefont {Ernzerhof}},\ }\bibfield
  {title} {\bibinfo {title} {{Generalized Gradient Approximation Made
  Simple}},\ }\href {https://doi.org/10.1103/PhysRevLett.77.3865} {\bibfield
  {journal} {\bibinfo  {journal} {Phys. Rev. Lett.}\ }\textbf {\bibinfo
  {volume} {77}},\ \bibinfo {pages} {3865} (\bibinfo {year}
  {1996})}\BibitemShut {NoStop}%
\bibitem [{\citenamefont {Bl{\"{o}}chl}(1994)}]{Blochl1994}%
  \BibitemOpen
  \bibfield  {author} {\bibinfo {author} {\bibfnamefont {P.~E.}\ \bibnamefont
  {Bl{\"{o}}chl}},\ }\bibfield  {title} {\bibinfo {title} {{Projector
  augmented-wave method}},\ }\href {https://doi.org/10.1103/PhysRevB.50.17953}
  {\bibfield  {journal} {\bibinfo  {journal} {Phys. Rev. B}\ }\textbf {\bibinfo
  {volume} {50}},\ \bibinfo {pages} {17953} (\bibinfo {year}
  {1994})}\BibitemShut {NoStop}%
\bibitem [{\citenamefont {Kresse}\ and\ \citenamefont
  {Joubert}(1999)}]{Kresse1999}%
  \BibitemOpen
  \bibfield  {author} {\bibinfo {author} {\bibfnamefont {G.}~\bibnamefont
  {Kresse}}\ and\ \bibinfo {author} {\bibfnamefont {D.}~\bibnamefont
  {Joubert}},\ }\bibfield  {title} {\bibinfo {title} {From ultrasoft
  pseudopotentials to the projector augmented-wave method},\ }\href
  {https://doi.org/10.1103/PhysRevB.59.1758} {\bibfield  {journal} {\bibinfo
  {journal} {Physical Review B}\ }\textbf {\bibinfo {volume} {59}},\ \bibinfo
  {pages} {1758} (\bibinfo {year} {1999})}\BibitemShut {NoStop}%
\bibitem [{\citenamefont {Togo}\ \emph {et~al.}(2023)\citenamefont {Togo},
  \citenamefont {Chaput}, \citenamefont {Tadano},\ and\ \citenamefont
  {Tanaka}}]{Togo2023}%
  \BibitemOpen
  \bibfield  {author} {\bibinfo {author} {\bibfnamefont {A.}~\bibnamefont
  {Togo}}, \bibinfo {author} {\bibfnamefont {L.}~\bibnamefont {Chaput}},
  \bibinfo {author} {\bibfnamefont {T.}~\bibnamefont {Tadano}},\ and\ \bibinfo
  {author} {\bibfnamefont {I.}~\bibnamefont {Tanaka}},\ }\bibfield  {title}
  {\bibinfo {title} {{Implementation strategies in phonopy and phono3py}},\
  }\href {https://doi.org/10.1088/1361-648X/acd831} {\bibfield  {journal}
  {\bibinfo  {journal} {J. Phys.: Condens. Matter}\ }\textbf {\bibinfo {volume}
  {35}},\ \bibinfo {pages} {353001} (\bibinfo {year} {2023})}\BibitemShut
  {NoStop}%
\end{thebibliography}%

\end{document}